\documentclass[aps, prd, superscriptaddress, preprintnumbers, floatfix, longbibliography,10pt,twocolumn]{revtex4-2}

\usepackage{ graphicx}
\usepackage{siunitx}
\usepackage{  amsfonts,amsmath,amssymb,amstext}
\usepackage{  color}
\usepackage{  comment}

\usepackage[colorlinks=true,urlcolor=blue,citecolor=blue,linkcolor=blue]{hyperref}
\usepackage{  bm}
\usepackage{  mathtools}

\usepackage[colorlinks=true,urlcolor=blue,citecolor=blue,linkcolor=blue]{hyperref}
\hypersetup{breaklinks=true}
\definecolor{purple}{rgb}{0.8,0,0.6}

\begin{document}
\title{Density of states of Dirac and Schr\"{o}dinger electrons in an in-plane Sauter potential
}

\author{O.M.~Cherniak}
\affiliation{Bogolyubov Institute for Theoretical Physics, Kyiv, 03143, Ukraine}

\author{S.G.~Sharapov}
\affiliation{Bogolyubov Institute for Theoretical Physics, Kyiv, 03143, Ukraine}

\author{V.P.~Gusynin}
\affiliation{Bogolyubov Institute for Theoretical Physics,  Kyiv, 03143, Ukraine}

\begin{abstract}
The Sauter electrostatic potential has served as a standard model for analytical studies
of Klein tunneling since the early 1930s. Here, we investigate the local and total densities
of states of two-dimensional massless and massive Dirac electrons in this potential.
The behavior of the wave functions and the local density of states (LDOS) depends on the ratio
of two characteristic length scales: the length $l$, where the central region of the Sauter potential is approximately linear, 
and and the electric length $l_e$, which determines the scale over which the wave function bends in the electric field.
We consider both the limit $l\lesssim l_e$, in which the step-like character of the potential is essential,
and the limit $l\gg l_e$, which corresponds to a uniform electric field.
To elucidate the role of Klein tunneling, also
known as Zener tunneling in narrow-gap semiconductors, we compare our results with
the LDOS of two-dimensional Schr\"{o}dinger  electrons.
We show that interband tunneling plays a significant role in generating a finite LDOS
from its vanishing value at the Dirac point. This highlights the important role of
in-plane electric fields in graphene.

\end{abstract}

\date{\today }\maketitle

\section{Introduction}
\label{sec:intro}

Scanning tunneling microscopy and spectroscopy
(STM/STS) measurements on graphene provide access to the local electronic density of states
with an energy resolution as fine as $\sim \SI{0.1}{meV}$ and sub-atomic spatial resolution
(see the reviews \cite{Andrei2012RPP,Morgenstern2011PSS}).
The obtained LDOS is not limited by the position of the Fermi energy, $\epsilon_{F}$;
both occupied and unoccupied states are accessible.
Furthermore, STM/STS measurements can be performed on gate-tunable graphene \cite{Zhang2008NP}.
Since STS makes it possible to determine the local Dirac point energy, ${\cal E}_\text{D}$, from the local minimum
in the tunneling conductance spectrum, it provides access to a real-space map of the built-in electrostatic potential.

At low sample bias, STM primarily probes the electronic states near the Fermi surface,
and a constant-current image represents a map of the LDOS at $\epsilon_{F}$
of two-dimensional electron gas (2DEG) at the surfaces of metals \cite{Burgi2002APA} or in
two-dimensional (2D) systems such as graphene \cite{Brihuega2008PRL, Zhang2009NP}.
Low-bias STM imaging  can reveal quantum interference or standing-wave patterns of  quasiparticles
arising from their elastic scattering by static defects or potential perturbations.
Fourier transforms of standing wave patterns can be used to identify the dominant scattering processes.
In particular, the absence of LDOS modulation with the wave vector $2 \mathbf{k}_F$, corresponding to
scattering between states $\mathbf{k}_F$ and $-\mathbf{k}_F$ (where $\mathbf{k}_F$ is the Fermi wave vector),
was interpreted as evidence for the suppression of backscattering in monolayer graphene on SiC \cite{Brihuega2008PRL}.
In contrast, such $2 \mathbf{k}_F$ scattering is observed in bilayer graphene.

The absence of backscattering is due to the fact that charge carriers in monolayer graphene are described
by the 2D Dirac equation and are chiral, where pseudospin and momentum are locked.
This property, together with the possibility of interband transitions,  where a charge carrier passing through
a potential step or barrier converts from
a conduction-band state to a valence-band state rather than being reflected, is associated with the realization
of the phenomenon of Klein tunneling in graphene \cite{Katsnelson2006NatPhys,Beenakker2008RMP,Allain2011EPJB,Katsnelson:2020}.
The term Klein tunneling refers to the counterintuitive prediction that, according to the Dirac equation,
fermions can pass through strong repulsive potentials without the exponential damping expected
in conventional quantum tunneling processes \cite{Calogeracos1999CP}.
It is worth noting that, in the theory of narrow-gap semiconductors, Klein tunneling is well known
as interband or Zener tunneling \cite{Zener1934PRSA}
(see also Refs.~\cite{Sonin2009PRB,Vandecasteele2010PRB} and references therein).

In graphene, this implies nearly perfect transmission through electrostatic barriers at normal incidence,
irrespective of the barrier height.
Transport experiments in graphene $p-n$ junctions and narrow heterostructures have observed signatures of
Klein tunneling, such as collimation, phase shifts in interference patterns, and transmission close to
theoretical predictions for sharp barriers. These observations confirm the qualitative picture and motivate
more refined models that incorporate barrier smoothness, disorder, and finite sample geometry (see, e.g., the reviews \cite{Allain2011EPJB,Young2011ARCMP}).

Nevertheless, as discussed above, local probe techniques such as STM/STS provide a useful
tool for studying systems with electrostatic barriers.
The aim of this study is to investigate the LDOS and DOS of two-dimensional Dirac electrons in
the presence of a {\em Sauter potential} and a homogeneous electric field
[see Eqs.~(\ref{Sauter}) and (\ref{E=const-potential})],
and to compare the results with those for a 2DEG with quadratic dispersion.

The Sauter potential (\ref{Sauter}) is widely used in modern literature \cite{Gavrilov2016PRD}.
Recall that Klein’s original and surprising result was obtained for an infinitely steep potential
ramp~\cite{Klein1929}. Since it sparked extensive discussion among theorists
(see, e.g., Refs.~\cite{Calogeracos1999CP,Gavrilov2016PRD}),
Sommerfeld’s assistant Sauter was the first to consider a less abrupt, yet still nonsmooth,
potential~\cite{Sauter1931}:
\begin{equation}
\label{Sauter-approx}
V(x) = \begin{cases}
0, & x < 0,\\
e E x, & 0 \leq x \leq l, \\
e E l, & x > l
\end{cases}
\end{equation}
with $- e <0$ denoting the electron charge. This potential
reduces to the Klein step in the limit of a large electric field~$E$, and $l \to 0$,
so that $E l = \mbox{const}$.
In a subsequent work~\cite{Sauter1932}, he also analytically studied a smoother potential,
\begin{equation}
\label{Sauter}
V(x) = V_0 \tanh \frac{x}{l},
\end{equation}
now known as the {\em  Sauter potential}. Here $l$ is the characteristic length scale over which the potential
varies linearly; for definiteness, we assume $V_0 >0$.
In both cases, Sauter considered massive Dirac particles and calculated the reflection
and transmission coefficients,
finding exponentially suppressed quantum-mechanical tunneling and identifying the conditions
under which the tunneling probability approaches the values obtained by Klein.

Choosing $V_0 = e E l$, the limit $l \to \infty$
in Eq.~(\ref{Sauter}) corresponds to a uniform electric field extending over all space.
\begin{equation}
\label{E=const-potential}
V(x) = e E x
\end{equation}
Although such a field configuration is not realistic, it allows for an exact analytical treatment 
and provides a semiclassical limit in which the solutions are expressed in terms of parabolic cylinder functions, 
which are considerably simpler than the hypergeometric functions arising for the general Sauter potential.

The paper is organized as follows. In Sec.~\ref{sec:schroedinger}, we consider LDOS in the nonrelativistic case,
in which the electron motion in an electrostatic potential is governed by the  Schr\"{o}dinger equation.
We first consider the generic Sauter potential (\ref{Sauter}), while Sec.~\ref{sec:E=const} is devoted to
the case of a constant electric field. The corresponding results are discussed in Sec.~\ref{sec:schroedinger-results}.
In Sec.~\ref{sec:dirac-analytic}, we present the analytical treatment of the LDOS of Dirac electrons in the Sauter potential,
while Sec.~\ref{sec:E=const-Dirac} is devoted to the case of a constant electric field. The results for the Dirac case,
including both gapless and gapped systems, are analyzed in Sec.~\ref{sec:dirac-results}. Finally, our conclusions are
presented in Sec.~\ref{sec:summary}.
Technical details are presented in Appendixes~\ref{sec:Faddeev-trick}, \ref{sec:Dirac-E=const} and
\ref{sec:Dirac-LDOS-E=const}. In particular, Appendix~C presents a new identity involving combinations of parabolic 
cylinder functions.


\section{Schr\"{o}dinger  case}
\label{sec:schroedinger}

\subsection{Model and Green's function}
\label{sec:model-schroedinger}

First, let us consider the 2D Schr\"{o}dinger Hamiltonian for a particle of mass
$m$:
\begin{equation}
\label{eq:Hamiltonian-def-S}
H_{\mathrm{S}} =-\frac{\hbar^2}{2m} \bm{\nabla}^2+V \left(\mathbf{r} \right),
\end{equation}
where $V \left(\mathbf{r} \right)$ is the Sauter potential defined in Eq.~(\ref{Sauter}).
The retarded Green’s function corresponding to the operator defined in
Eq.~(\ref{eq:Hamiltonian-def-S}) satisfies the following equation:
\begin{equation}
\label{eq:green-def-S}
\left(\mathcal{E}+i0 -H_{\mathrm{S}} \right)
G_{\mathrm{S}} \left(\mathbf{r},\mathbf{r}^{\prime};\mathcal{E}+i0 \right) =
\delta \left( \mathbf{r} - \mathbf{r}^{\prime}\right),
\end{equation}
where $\mathcal{E}$ is the energy.
Since the potential $V \left(\mathbf{r} \right)$ depends only on the $x$-coordinate,
the Green's function can be written as the Fourier transform over the $y$-coordinate:
\begin{equation}
\label{eq:k-Fourier}
{G}_{\mathrm{S}}\left(\mathbf{r},\mathbf{r}'; \mathcal{E}\right)=
\int\limits_{-\infty}^\infty\frac{dk}{2\pi}e^{ik(y-y')}{G}_{\mathrm{S}}
\left(x,x';k,\mathcal{E}\right).
\end{equation}
Here the function ${G}_{\mathrm{S}}\left(x,x';k,\mathcal{E}\right)$
satisfies the equation (omitting for the moment the $+i0$ term)
\begin{equation}
\label{eq:green-bar-fourier-S}
\begin{split}
\left(\frac{\hbar^2}{2m}\partial_x^2-\frac{\hbar^2k^2}{2m}+ \mathcal{E}-V_0 \tanh \frac{x}{l}\right)
{G}_{\mathrm{S}} \left(x ,x^{\prime};k,\mathcal{E} \right) & \\
=\delta(x-x').&
\end{split}
\end{equation}
By introducing the dimensionless coordinate $u = x/l$,
the potential strength $v_0$, the energy $\varepsilon$,
and the Green's function $G_{\mathrm{S}}(u,u',\varepsilon)$:
\begin{equation}
\label{dimensionless-S}
\begin{split}
& u= \frac{x}{l}, \quad v_0= \frac{V_0}{\mathcal{E}_l}, \quad \varepsilon= \frac{\mathcal{E}}{\mathcal{E}_l},
\quad \mathcal{E}_l = \frac{\hbar^2}{2 m l^2},
\\
& G_{\mathrm{S}}(u,u',\varepsilon)= \frac{\hbar^2}{2m l} G_{\mathrm{S}}\left(x,x';k,\mathcal{E}\right),
\end{split}
\end{equation}
Eq.~(\ref{eq:green-bar-fourier-S}) is rewritten as:
\begin{equation}
\label{eq:green-dimensionless}
\left(\partial_u^2-k^2l^2+\varepsilon-v_0\tanh u\right)G_{\mathrm{S}}(u,u',\varepsilon)=\delta(u-u').
\end{equation}

The Green's function  $G_{\mathrm{S}}(u,u',\varepsilon)$ is constructed in the standard way
\cite{Naimark:book,Stone2009} using two independent solutions of the homogeneous equation
\begin{equation}
\label{homogeneouseq:chi}
\left(\partial_u^2-k^2l^2+\varepsilon-v_0  \tanh u\right)\chi(u)=0
\end{equation}
which  are square-integrable at $u=-\infty$ and $u=+\infty$, denoted by $\chi_l(u)$ and $\chi_r(u)$, respectively.
The Green's function is then obtained according to the rule   
\begin{equation}
\label{G-def}
\begin{split}
&  G(u,u',\varepsilon) =\frac{1}{W[\chi_l(u),\chi_r(u)]} \\
& \times \left[\theta(u-u')\chi_r(u)\chi_l(u')+\theta(u'-u)\chi_r(u')\chi_l(u)\right],
\end{split}
\end{equation}
where
\begin{equation}                                                     
\label{W}
W[\chi_l(u),\chi_r(u)]=\chi_l(u)\chi_r^\prime(u)-\chi_l^\prime (u) \chi_r(u)
\end{equation}
is the Wronskian of the two linearly independent solutions, which is independent of
the variable $u$ because Eq.~(\ref{homogeneouseq:chi}) contains no first-derivative term.

The closed form of Eq.~(\ref{G-def}) is more convenient for our purposes than
a more conventional representation in terms of the eigenfunctions and eigenvalues
of Eq.~(\ref{homogeneouseq:chi}) which requires the explicit expression for the
eigenvalues.

\subsection{General solution and explicit form of the Green's function}
\label{sec:solution-GF}

Introducing the variable $z=\left[1+\tanh u \right]/2$,
Eq.~(\ref{homogeneouseq:chi})  can be rewritten as
\begin{equation}
\label{eq:chi-bar-main-S}
\begin{aligned}
&\chi^{\prime\prime}(z) + \frac{1-2 z }{z(1-z)} \chi^{\prime} (z)  - \frac{\left( 2 v_0 z-v_0-\varepsilon \right) - k^2 l^2 }{4 z^2 (1-z)^2}  \chi(z)=0.
 \end{aligned}
\end{equation}
This equation belongs to the class of Fuchsian equations with three regular singular points at
$z=0,\,1,\,\infty$. Therefore, its solutions can be expressed in terms of Gauss hypergeometric functions. To bring the equation to the canonical hypergeometric form, we make the substitution
$ \chi(z) = z^{\alpha}(1-z)^{\beta} f(z)$, where
\begin{equation}
\label{def:alpha,beta}
\alpha=\frac{\sqrt{k^2 l^2 -\left( \varepsilon + v_0 \right)}}{2}, \qquad
\beta=\frac{\sqrt{k^2 l^2 -\left( \varepsilon - v_0 \right)}}{2}.
\end{equation}
Using the solutions that are regular at
$z = 0$ and $z=1$, we obtain the left and right solutions \cite{NIST:2010:book}:
\begin{equation}
\label{eq:chi-solution-v1-S}
\begin{aligned}
&\chi_l(u)=z^\alpha(1-z)^\beta {}_2F_1\left(a,b;c;z\right),\\
&\chi_r(u)=z^\alpha(1-z)^\beta {}_2F_1\left(a,b;a+b+1-c;1-z\right),
\end{aligned}
\end{equation}
where ${}_2F_1\left(a,b;c;z\right)$ is the hypergeometric function with
\begin{equation}
\label{abc-Schrodinger}
a=1+\alpha+\beta,\qquad b=\alpha+\beta,\qquad c=1+2\alpha.
\end{equation}
In terms of the variable $u$, the functions $\chi_{l,r}(u)$ take the form:
\begin{equation}
\label{solutions-nonrel}
\begin{split}
\chi_l(u) & = e^{2\alpha u}{}_2F_1\left(\alpha-\beta,\alpha+\beta;1+2\alpha;-e^{2 u}\right),\\\\
\chi_r(u) & = e^{-2\beta u}{}_2F_1\left(\beta-\alpha,\alpha+\beta;1+2\beta;-e^{-2 u}\right),
\end{split}
\end{equation}
where we used the relation ${}_2F_1\left(a,b;c;z\right)=(1-z)^{-b}{}_2F_1\left(c-a,b;c;\frac{z}{z-1}\right)$.
The parameters $\alpha$, $\beta$ are defined in (\ref{def:alpha,beta}) with $\varepsilon+i 0$, and
${\rm Re}\,\alpha>0$, ${\rm Re}\,\beta>0$.
Notice that the function $\chi_r(u)$ is obtained from $\chi_l(u)$ by the replacement $u\to-u$ and $\alpha\leftrightarrow\beta$.
Since the Wronskian of of the two solutions  $\chi_{l,r}(u)$
is independent of $u$, it may be evaluated at $u \to \infty$ ($z=1$), giving
\begin{equation}
\label{Wroskian-nonrel}
W[\chi_l(u),\chi_r(u)]=-\frac{2\Gamma(1+2\alpha)\Gamma(1+2\beta)}{\Gamma(1+\alpha+\beta)\Gamma(\alpha+\beta)}.
\end{equation}
Thus, using the solutions (\ref{solutions-nonrel}) together with the Wronskian (\ref{Wroskian-nonrel})
in Eq.~(\ref{G-def}), the Green's function
$G_{\mathrm{S}}\left(x,x';k,\mathcal{E}\right)$ can be constructed.

\subsection{Local and full density of states}
\label{sec:LDOS-GF}

The LDOS per spin is defined via the Green's function Eq.~(\ref{eq:green-bar-fourier-S})
as follows
\begin{equation}
\label{LDOS-nonrel}
\rho_{\mathrm{S}}\left(\mathbf{r}; \mathcal{E}\right) = - \frac{1}{\pi} \mbox{Im}
{G}_{\mathrm{S}}\left(\mathbf{r},\mathbf{r}; \mathcal{E} + i0\right).
\end{equation}

As $V(\mathbf{r})$ depends only on $x$, the LDOS
\begin{equation}
\label{eq:ldos-electric-main-explicit-S}
\begin{aligned}
\rho_{\mathrm{S}} (x;\mathcal{E})&=\frac{m l}{\pi \hbar^2} \mbox{Im}
\int_{-\infty}^{+\infty}\frac{dk}{2\pi} \frac{\Gamma\left(a\right)\Gamma\left(b\right) \chi_{r}\left(u \right) \chi_{l}\left(u \right) } {\Gamma\left(1+2\alpha\right)\Gamma\left(1+2\beta\right)}
\end{aligned}
\end{equation}
is also independent of $y$.
Accordingly, the total DOS per unit area and per spin is obtained by averaging the LDOS over $x$
\begin{equation}
\label{full-DOS-def}
\rho_{\mathrm{S}}(\mathcal{E})=\frac{1}{2 L}\int\limits_{-L}^{L}dx
\rho_{\mathrm{S}}(\mathbf{r};\mathcal{E}),
\end{equation}
where $L$ is the system length in the  $x$-direction.

In the limit $v_0\rightarrow 0$, Eq.~(\ref{eq:ldos-electric-main-explicit-S}) reduces to the well-known result for a 2DEG: 
\begin{equation}
\label{rho0}
\rho_{\mathrm{S}} (\mathbf{r};\mathcal{E})= \rho_0 \theta (\mathcal{E}), \quad \rho_0 = \frac{m}{2 \pi \hbar^2} .
\end{equation}
This follows by using the identity $ {}_{2} F_{1} \left( 0,b;c; z\right)=1$ 
and integrating the resulting simple expression over $k$.

Now we turn to the general case, $v_0 \neq 0$.
Although the LDOS (\ref{eq:ldos-electric-main-explicit-S}) involves only a single integration over
the wave vector
$k$, the full DOS (\ref{full-DOS-def}) requires an additional spatial integration over
$x$, a trick suggested by Faddeev \cite{Faddeev1967} (see also Refs.~\cite{Vega1982PRD,Takhtajan2020RMS})
allows the full DOS to be obtained analytically (see Appendix~\ref{sec:Faddeev-trick-nonrel}).
Substituting Eq.~(\ref{eq:ldos-electric-main-explicit-S}) into Eq.~(\ref{rho0}), we obtain
\begin{equation}
\label{full-DOS-1}
\rho_{\mathrm{S}} (\mathcal{E})=
-\frac{m l^2}{\pi L\hbar^2}{\rm Im}\int\limits_{-\infty}^\infty\frac{dk}{2\pi}\int\limits_{-L/l}^{L/l} du \frac{\chi_l(u)\chi_r(u)}{W[\chi_l(u),\chi_r(u)]}.
\end{equation}
The integral over $u$ in Eq.~(\ref{full-DOS-1}) is evaluated in Eq.~(\ref{int}).
In the limit of an infinitely large system, $L \gg l$,  the leading contribution to the full DOS per spin
reads
\begin{equation}
\label{DOS-large-L}
\rho_{\mathrm{S}} (\mathcal{E})=\frac{m}{4\pi\hbar^2}\left[\theta(\varepsilon+v_0)+\theta(\varepsilon-v_0) \right].
\end{equation}
For $L \gg l$, the steep part of the potential (\ref{Sauter}) becomes negligible, and the system effectively
consists of two regions. Accordingly, the DOS in Eq.~(\ref{DOS-large-L}) is given by the sum of the two DOS
expressions (\ref{rho0}) evaluated at $\mathcal{E}\pm V_0$.

\subsection{Constant electric field limit}
\label{sec:E=const}

As noted in the Introduction, the linear potential of Eq.~(\ref{E=const-potential}), corresponding to a uniform field
$E= \mbox{const}$, is recovered from the Sauter potential (\ref{Sauter}) in the limit $l \to \infty$
with $V_0 = e E l$.
The LDOS in the constant-electric-field limit can, in principle, be obtained directly from Eq.~(\ref{eq:ldos-electric-main-explicit-S}).
However, taking this limit analytically is rather cumbersome. Since the problem of a constant electric field has already been
studied in the literature \cite{Zawadzki1997PRB,Zawadzki1999APP}, we will simply use the results obtained in those works.
In these works, the LDOS was evaluated directly from its definition
\begin{equation}
\label{LDOS-via-WF}
\rho_{\mathrm{S}} (\mathbf{r};\mathcal{E})= \sum_\alpha |\psi_\alpha (\mathbf{r}) |^2
\delta (\mathcal{E} - \mathcal{E}_\alpha ),
\end{equation}
where $\psi_\alpha (\mathbf{r})$ denote the solutions of the Schr\"{o}dinger equation.
For the potential in Eq.~(\ref{E=const-potential}), the solutions  normalized to a delta function in energy
are expressed in terms of Airy function $\mbox{Ai}(y)$: 
\begin{equation}
\label{Airy-solution}
\psi_\alpha (x) = \left(\frac{4 m^2}{e E \hbar^4} \right)^{1/6} \mbox{Ai} 
\left(  \frac{x}{l_e} - \frac{\mathcal{E} -k^2/(2m) }{\mathcal{E}_e} \right),
\end{equation}
where
\begin{equation}
\label{electric-length-energy-nonrel}
l_e = \left(\frac{ \hbar^2}{2 m e E} \right)^{1/3}, \qquad \mathcal{E}_e = e E l_e = \frac{\hbar^2}{2 m l_e^2}
\end{equation}
are the electric length and the corresponding energy scale, respectively.
The solution (\ref{Airy-solution}) describes a standing wave to the left of the barrier and an evanescent wave to its right.

The summation over all quantum numbers in Eq.~(\ref{LDOS-via-WF})  yields, in the two-dimensional case,
the expression \cite{Zawadzki1999APP}
\begin{subequations}
\label{LDOS-nonrel-linear}
\begin{align}
\rho_{\mathrm{S}} (x;\mathcal{E}) & = \frac{m}{\pi\hbar^2} I ( c ), \quad c = \frac{x}{l_e} - \frac{\mathcal{E}}{\mathcal{E}_e} \\
\label{I}
I(c)  & = \int_0^\infty \frac{dt}{\sqrt{t}} \mbox{Ai}^2(t+c).
\end{align}
\end{subequations}

The function can be expressed
in terms of the function $\mbox{Ai}_1(y)$ \cite{Vallee2004book}:
\begin{equation}
I(c)=\frac{1}{2} \mbox{Ai}_1(2^{2/3}c),\qquad \mbox{Ai}_1(y)=\int_y^\infty \mbox{Ai}(t)dt.
\end{equation}
In particular, taking into account that $\mbox{Ai}_1(0) = 1/3$ \cite{Vallee2004book}, we find the value of the LDOS at
$x =\mathcal{E}/e E $ (at the point $c =0$):
\begin{equation}
\label{LDOS-exceptional-point-nonrel}
\rho_{\mathrm{S}} \left(x=\mathcal{E}/e E,\mathcal{E} \right)= \frac{m}{6 \pi\hbar^2}.
\end{equation}

Further, using the representation (\ref{LDOS-nonrel-linear})
in conjunction with Eq.~(9.10.4) of \cite{NIST:2010:book}, one readily derives
the asymptotic expression for the LDOS in the limit of large negative $\mathcal{E}/\mathcal{E}_e$ at fixed $x$ ($c \to \infty$):
\begin{equation}
\label{FK-effect}
\rho_{\mathrm{S}} (x;\mathcal{E})\simeq \frac{m}{\pi\hbar^2}\frac{1}{4\sqrt{2\pi}c^{3/4}}\exp\left(-\frac{4}{3}c^{3/2}\right).
\end{equation}
This exponentially decaying tail underlies
the Franz–Keldysh effect \cite{YuCardona2005}, namely the electric-field-induced optical interband absorption at
photon energies below the direct band edge.
In opposite limit, $\mathcal{E} \to +\infty$ (corresponding to $c \to - \infty$),
Eqs.~(9.10.6) and (9.10.11) of \cite{NIST:2010:book} lead to
\begin{equation}
\label{FK-osc}
\begin{split}
& \rho_{\mathrm{S}} (x;\mathcal{E}) \\
& \simeq  \frac{m}{2\pi\hbar^2}\left[1-\frac{1}{\sqrt{2\pi}(-c)^{3/4}}\cos\left(\frac{4}{3}(-c)^{3/2}+\frac{\pi}{4}\right)\right].
\end{split}
\end{equation}
Thus, at large positive energies, the LDOS exhibits oscillations as it approaches the free value
$\rho_0$, oscillating about this value with progressively decreasing amplitude.

As follows from Eq.~(\ref{LDOS-nonrel-linear}),
the length $l_e$ sets the scale over which the wave function bends
in a constant electric field and allows one to introduce another dimensionless coordinate $x/l_e$.
It is sensible to introduce the electric length even for the Sauter potential as follows
\begin{equation}
\label{electric-length-nonrel}
l_e = \left( \frac{\hbar^2 l}{2 m V_0} \right)^{1/3},
\end{equation}
Then the dimensionless potential strength defined by Eq.~(\ref{dimensionless-S})
in the Schr\"{o}dinger case can be expressed via the ratio of the lengths $l/l_e$
as follows: $v_0 = l^3/l_e^3$. Clearly, the $E= \mbox{const}$ limit is realized for $l \gg l_e$ or $v_0 \gg 1$.
This regime may also be viewed as semiclassical, as the corresponding solutions are given by Airy functions with
the characteristic length scale $l_e$.

\subsection{Results for the Schr\"{o}dinger case}
\label{sec:schroedinger-results}

\begin{figure}[!htb]
\includegraphics[width=.45\textwidth]{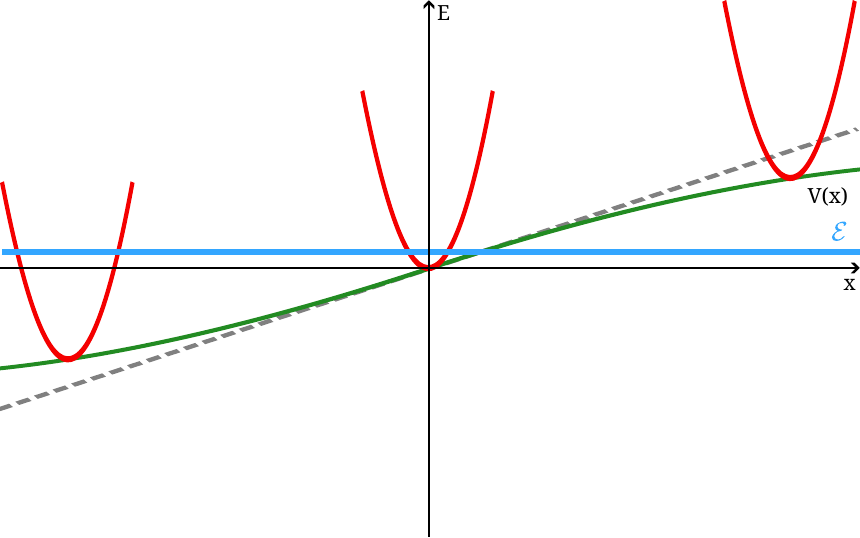}
\caption{Band structure across the Sauter potential (\ref{Sauter}) (green line) and its
linear approximation, Eq.~(\ref{E=const-potential}) (grey dashed line). The energy of the
electrons is $\mathcal{E}$ (horizontal blue line).
In the situation shown, the electron lies within the band for $x<0$ and $x =0$,
whereas for $x>0$, its energy is below the band edge.
}
\label{fig:band-S}
\end{figure}

\begin{figure*}[!htb]
\includegraphics[width=.9\textwidth]{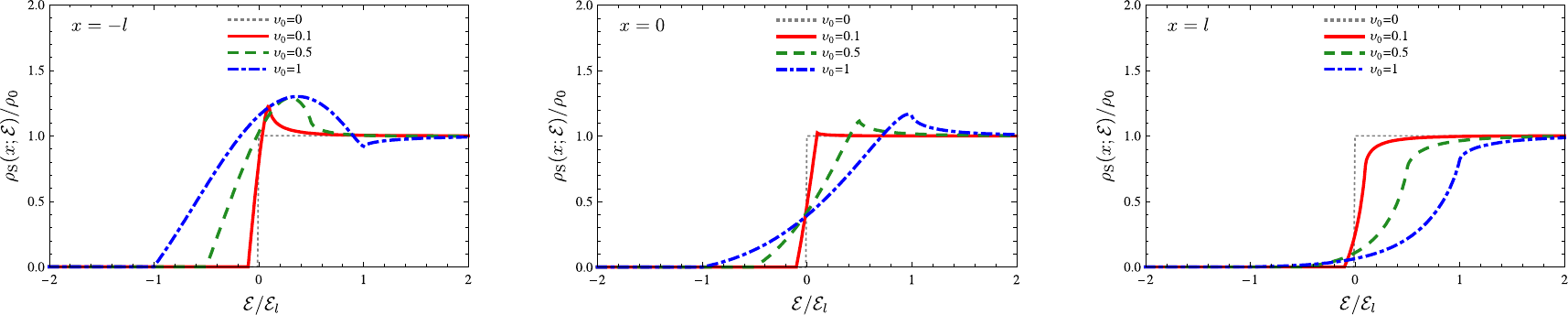}
\caption{The LDOS computed for Sauter potential, $\rho_{\mathrm{S}} (x;\mathcal{E})$
in units of $\rho_0$, vs energy $\mathcal{E}$ in  units
of $\mathcal{E}_l$, Eq.~(\ref{dimensionless-S}), for $x=-l,0,l$ and four values of $v_0 \leq 1$.
}
\label{fig:DoS-S1}
\end{figure*}

\begin{figure*}[!htb]
\includegraphics[width=.9\textwidth]{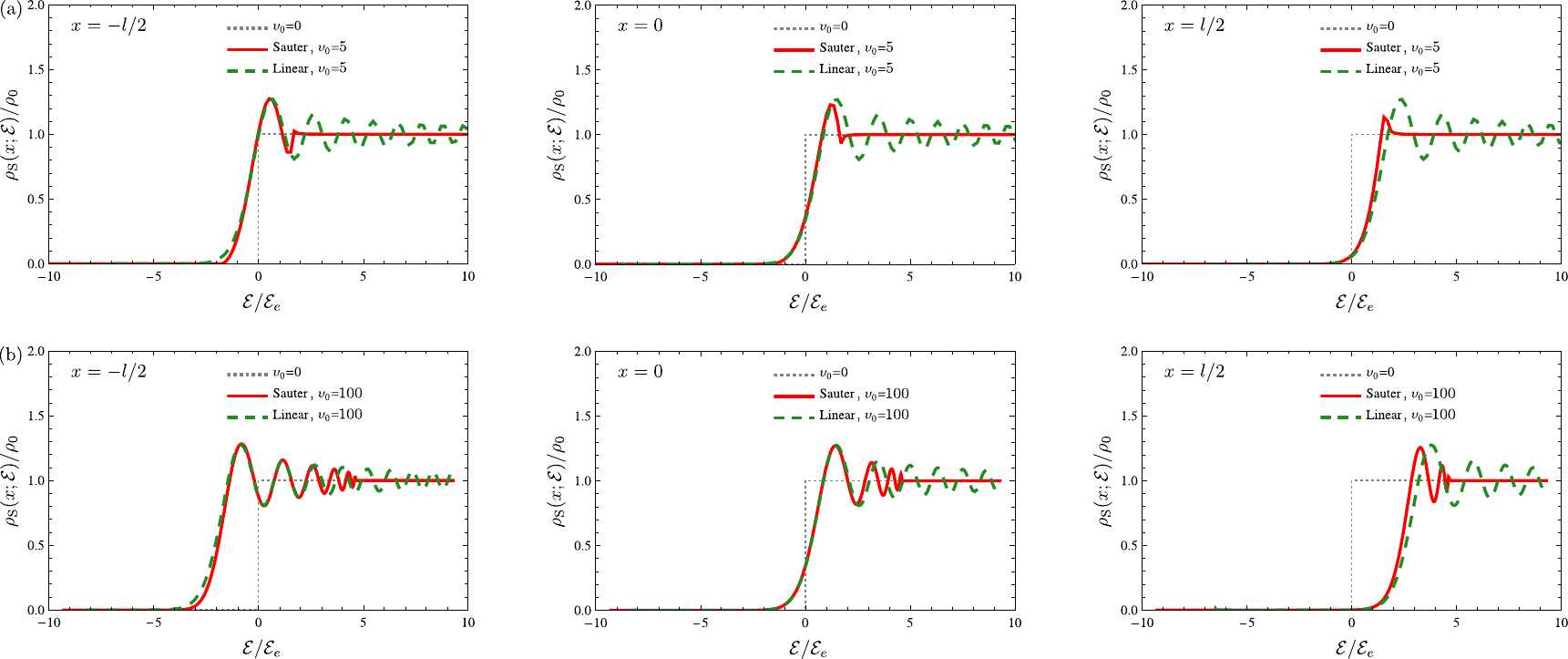}
\caption{The  LDOS, $\rho_{\mathrm{S}} (x;\mathcal{E})$ in units of $\rho_0$, vs energy $\mathcal{E}$ in  units
of
$\mathcal{E}_e $, Eq.~(\ref{electric-length-energy-nonrel}), for $x=-l/2,0,l/2$. The solid red
and dashed green curves are for the Sauter and linear potentials, respectively.
The thin dashed black line is for $v_0 =0$.
Upper panel (a) $v_0 = 5$. Lower panel (b)  $v_0 = 100$.}
\label{fig:DoS-S2}
\end{figure*}

The schematic of the potential and the band structure
for the Schr\"{o}dinger electrons is shown in Fig.~\ref{fig:band-S}.
In Figs.~\ref{fig:DoS-S1} and \ref{fig:DoS-S2}, we present the LDOS computed for $v_0 \leq 1$ and $v_0 > 1$, respectively.
In particular, Fig.~\ref{fig:DoS-S1} is obtained using Eq.~(\ref{eq:ldos-electric-main-explicit-S}), whereas in Fig.~\ref{fig:DoS-S2}
the solid red curves are also calculated from Eq.~(\ref{eq:ldos-electric-main-explicit-S}), while the dashed green
curves are obtained from Eq.~(\ref{LDOS-nonrel-linear}).
In the absence of potential, $v_0=0$, the LDOS profile reduces to the free 2DEG gas profile [Eq.~(\ref{rho0})] shown by the thin dashed 
grey line,
for which no states are available at $\mathcal{E} <0$.  A similar contribution of the 2DEG
at the surfaces of metals may indeed be observed \cite{Burgi2002APA}.
The other curves with $0 < v_0 \leq 1$ in Fig.~\ref{fig:DoS-S1} correspond to the case $l \leq l_e$, where
the potential varies rapidly.
The LDOS $\rho_{\mathrm{S}} (x=-l;\mathcal{E})$ and $\rho_{\mathrm{S}} (x=0;\mathcal{E})$ for $\mathcal{E} > 0$
each exhibit a single peak whose width increases as $v_0$ is raised from $0.1$ to $1$.
For $v_0 = 1$ a dip also develops in $\rho_{\mathrm{S}} (x=-l;\mathcal{E})$.
This behavior differs markedly from that shown in Fig.~\ref{fig:DoS-S2} for the $E= \mbox{const}$
limit, where the LDOS exhibits oscillations associated with the Airy-function solutions.
For  $\mathcal{E} < 0$, the LDOS develops tails extending into the classically forbidden region.
These tails reach down to the energy
$\varepsilon = - v_0$ (equivalently, $\mathcal{E} = - V_0$), and at $x=-l$ the LDOS exhibits a kink at this energy.
Those features are the signatures of the fully quantum limit, in which the step-like character of the potential,
rather than a uniform electric field, becomes essential. In this case, it is crucial to construct the Green’s function
using the full solutions (\ref{solutions-nonrel}) expressed in terms of hypergeometric functions.

The semiclassical regime characterized by $v_0 > 1$ is presented in Fig.~\ref{fig:DoS-S2}.
A comparison of the solid red and dashed green curves shows that the LDOS obtained from the exact solution of the Sauter problem, Eq.~(\ref{eq:ldos-electric-main-explicit-S}), agrees reasonably well with that computed using Eq.~(\ref{LDOS-nonrel-linear})
for the linear potential, Eq.~(\ref{E=const-potential}), even for the relatively small value $v_0 =5$.
The best agreement is obtained at $x=0$, corresponding to the center of the approximately linear region of the Sauter potential.
For $\mathcal{E} > 0$ , the characteristic Airy-function oscillations are clearly visible up to energies of order
$V_0$.
We emphasize that, in Fig.~\ref{fig:DoS-S2}, the energy is measured in units of electric energy scale
$\mathcal{E}_e = \hbar^2/(2 m l_e^2)$.
This energy scale characterizes the exponentially decaying tail that develops in the classically forbidden region,
$\mathcal{E} < 0$, in the electric-field-dominated limit [see Eq.~(\ref{FK-effect})].
Indeed, the LDOS is seen to decay on the scale $\mathcal{E} \approx - 1.3 \mathcal{E}_e$ for both  $v_0 =5$ and $v_0 = 100$ at $x=0$.
As mentioned above, the exponentially decaying tail underlies the Franz–Keldysh effect.

As follows from Eq.~(\ref{LDOS-nonrel-linear}), the LDOS depends on a single variable,
$c = x/l_e - \mathcal{E}/\mathcal{E}_e$,
and therefore the Airy-function oscillations are present for all negative values of $c$,
since the electric field is assumed to be uniform throughout the entire space in the
$E= \mbox{const}$ model.
In contrast, the exact solution for the Sauter potential, which provides a more realistic description,
does not possess this property. Consequently, at positions $x = \pm l/2$, i.e., closer to the boundaries
of the approximately linear region of the potential, the agreement between the exact and semiclassical solutions
becomes progressively worse.

\section{Dirac case: analytical consideration}
\label{sec:dirac-analytic}

\subsection{Model and Green's function}
\label{sec:model-dirac}

The low-energy description of graphene is based on a pair of the
independent effective 2D Dirac Hamiltonians (see e.g. \cite{Gusynin2008LTP,Herasymchuk2024PRB})
\begin{equation}
\label{eq:Hamiltonian-def}
H_{\mathrm{D}}= \xi v_{F} \bm{\sigma} \cdot \mathbf{p} +  \xi \sigma_{z} \Delta
+\sigma_{0} V \left(\mathbf{r} \right),
\end{equation}
where $\bm{\sigma}=\left(\sigma_{x},\sigma_{y}\right)$ are the Pauli matrices, $\sigma_{0}$ is the unit $2 \times 2$ matrix,
$p_{i}=-i\hbar \partial_{i}$ with $i=x,y$ are the momentum operators.
The two-dimensional momentum $\mathbf{p} = (p_x, p_y)$ is measured relative to the two inequivalent
$\mathbf{K}_\xi$ points ($\xi = \pm$)  in the Brillouin zone, and  $v_{F}$ is the Fermi velocity.
Here $V(\mathbf{r})$ denotes the external potential; we again consider the Sauter potential (\ref{Sauter}).

The gap $\Delta$ considered in the present paper corresponds to a time-reversal-symmetry-preserving gap and
is associated with the carrier density imbalance between the $A$ and $B$ sublattices. In what follows,
it is more convenient to transfer the factor $\xi$ to the mass term proportional to
$\sigma_z$ by means of an appropriate unitary transformation \cite{Akhmerov2008PRB}.

The retarded Green’s function corresponding to the operator $H_{\mathrm{D}}$ satisfies the following equation
\begin{equation}
\label{eq:green-def}
\left(\mathcal{E}+i0 -H_{\mathrm{D}}\right) G_{\mathrm{D}} \left(\mathbf{r},\mathbf{r}^{\prime};\mathcal{E}+i0 \right) = \delta \left( \mathbf{r} - \mathbf{r}^{\prime}\right).
\end{equation}
We seek the Green's function  $G_{\mathrm{D}}$  in the form
\begin{equation}
\label{eq:green-v1}
 G_{\mathrm{D}} \left(\mathbf{r},\mathbf{r}^{\prime};\mathcal{E} \right)=\left[\mathcal{E}-V(x) -i  \hbar v_F \sigma_{i} \partial_{i}
  + \xi \sigma_z \Delta \right] \bar{G} \left(\mathbf{r},\mathbf{r}^{\prime};\mathcal{E} \right).
\end{equation}
Thus, the function $\bar{G}$ satisfies the equation (omitting for the moment the $+i0$ term)
\begin{equation}
\label{eq:G-bar-main-v0}
\begin{aligned}
 &\Big\{ \hbar^2 v_F^2 \partial_{i}^{2}  - i \xi \hbar v_F\sigma_{i} \partial_{i} V(x)- \Delta^2\\
 &+ \left[\mathcal{E}- V(x) \right]^2  \Big\}  \bar{G} \left(\mathbf{r},\mathbf{r}^{\prime};\mathcal{E} \right)=\delta \left( \mathbf{r} - \mathbf{r}^{\prime} \right).
 \end{aligned}
\end{equation}

As in the previous case,  since the potential $V(\mathbf{r})$ depends only on the $x$-coordinate, the function
$\bar{G}$ can be written in the form
\begin{equation}
\label{eq:green-bar-fourier}
  \bar{G} \left(\mathbf{r},\mathbf{r}^{\prime};\mathcal{E} \right) = \int_{-\infty}^{+\infty} \frac{dk}{2\pi} e^{ik\left(y-y^{\prime}\right)}   \bar{G} \left(x ,x^{\prime};k,\mathcal{E} \right).
\end{equation}

The dimensionless coordinate $u = x/l$ is introduced as in the Schr\"{o}dinger case,
while the energy scale $\mathcal{E}_l$ used to define the dimensionless potential strength $v_0$, the energy $\varepsilon$,
the gap $\delta$, and the Green's function $\bar{G}(u,u',\varepsilon)$, differs from that introduced in Eq.~(\ref{dimensionless-S}):
\begin{equation}
\label{dimensionless-D}
\begin{split}
v_0= \frac{V_0}{\mathcal{E}_l}, \quad \varepsilon= \frac{\mathcal{E}}{\mathcal{E}_l}, \quad
\delta= \frac{\Delta}{\mathcal{E}_l}, \quad \mathcal{E}_l = \frac{\hbar v_F}{l},
\\
\bar{G}(u,u';\varepsilon)= \frac{\hbar^2 v_F^2}{l} \bar{G} \left(x,x';k,\mathcal{E}\right).
\end{split}
\end{equation}
Note that we retain the same notation for $v_0$, $\varepsilon$ and $\mathcal{E}_l$
as in Sec.~\ref{sec:model-schroedinger}.

Accordingly, Eq.~(\ref{eq:G-bar-main-v0})  with  Sauter potential is written as:
\begin{equation}
\label{eq:G-bar-main}
\begin{aligned}
& \bigg[ \partial_{u}^2 - k^2 l^2 - \delta^2 - i\xi \sigma_{x}v_0\frac{1}{\cosh^2 u}   \\
&+ \left( \varepsilon - v_0  \tanh u  \right)^2 \bigg]   \bar{G} \left(u,u^{\prime}; \varepsilon \right)
=\delta \left( u - u^{\prime} \right).
\end{aligned}
\end{equation}

The off-diagonal $\sim \sigma_x$ term in Eq.~(\ref{eq:G-bar-main-v0})
can be diagonalized using the transformation
$P  \bar{G} \left(u,u^{\prime}; \varepsilon \right) P=\text{diag} \left(  \bar{G}_{+}, \bar{G}_{-}\right)$,
where the matrix $P$ is given by
\begin{equation}
\label{eq:P-transform-def}
\begin{aligned}
P=\frac{1}{\sqrt{2}} \left( \begin{array}{cc}
1&1\\
1&-1
\end{array} \right),\quad P^2=\sigma_{0}.
\end{aligned}
\end{equation}
Thus, we arrive at a pair of independent equations:
\begin{equation}
\label{eq:G-bar-main-diag}
\begin{aligned}
&\bigg[  \partial_{u}^2 - k^2 l^2 - \delta^2 -  \frac{i \xi \sigma v_0}{\cosh^2 u }  \\
&+ \left( \varepsilon -  v_0  \tanh u \right)^2 \bigg]   \bar{G}_{\sigma} \left(u,u^{\prime};\varepsilon \right)
=\delta \left( u - u^{\prime} \right)
\end{aligned}
\end{equation}
with $\sigma=\pm$.

Hence, the problem of finding the Green's function of Eq.~(\ref{eq:green-def}) is reduced to the finding of the one-dimensional
Green’s function $\bar{G}_{\sigma} \left(u,u^{\prime}; \varepsilon \right)$ of Eq.~(\ref{eq:G-bar-main-diag}).
In Sec.~\ref{sec:solution-GF-Dirac}, we construct this Green’s function by employing the scheme outlined at the end of Sec.~\ref{sec:model-schroedinger} for Eq.~(\ref{G-def}). Specifically, the construction is based on two linearly
independent solutions of the homogeneous equation corresponding to Eq.~(\ref{eq:G-bar-main-diag}), denoted by
$\chi_{l}(u;\sigma)$ and $\chi_{r}(u;\sigma)$, which are square-integrable at $u = - \infty$ and $u = \infty$, respectively.

\subsection{General solution and explicit form of the Green's function}
\label{sec:solution-GF-Dirac}

Analogously to the treatment of Eq.~(\ref{homogeneouseq:chi}), we introduce the variable
$z=\left[1+\tanh u \right]/2$ and recast Eq.~(\ref{eq:G-bar-main-diag}) as
\begin{equation}
\label{eq:chi-bar-main}
\begin{aligned}
&\chi^{\prime\prime}(z) + \frac{1-2 z }{z(1-z)} \chi^{\prime} (z) -\frac{i \xi \sigma v_0}{z (1-z)} \chi(z) \\
+& \frac{\left( 2 v_0 z-v_0-\varepsilon \right)^2 - \delta^2 - k^2 l^2 }{4 z^2 (1-z)^2}  \chi(z)=0.
 \end{aligned}
\end{equation}
Since Eq.~(\ref{eq:chi-bar-main}) has the same structure as Eq.~(\ref{eq:chi-bar-main-S}), the substitution
$\chi(z) = z^{\alpha}(1-z)^{\beta} f(z)$, where
\begin{equation}
\label{Dirac:alpha-beta}
\begin{split}
& \alpha=\frac{\sqrt{k^2l^2 + \delta^2 -(\varepsilon+v_0)^2}}{2},\\
& \beta= \frac{\sqrt{k^2l^2 +\delta^2 -(\varepsilon-v_0)^2}}{2},
\end{split}
\end{equation}
transforms it into the canonical hypergeometric equation
\begin{equation}
z(1-z)f''(z)+[c-(a_\sigma + b_\sigma +1)z]f'(z)-a_\sigma b_\sigma f(z)=0
\end{equation}
with the following coefficients
\begin{equation}
\label{abc-Dirac}
a_\sigma=1+\alpha+\beta-iv_0\sigma,\quad b_\sigma=\alpha+\beta+iv_0\sigma, \quad
c = 1 + 2 \alpha.
\end{equation}

As before, we assume $V_0>0$.  The left and right solutions of Eq.~(\ref{eq:chi-bar-main})
are again given by Eq.~(\ref{eq:chi-solution-v1-S}). However, the parameters $a$, $b$ and $c$  are
now determined by Eq.~(\ref{abc-Dirac}) with $\alpha$ and $\beta$ defined in Eq.~(\ref{Dirac:alpha-beta})
rather than by Eq.~(\ref{abc-Schrodinger}).
Accordingly, in terms of the dimensionless variable $u$, these solutions acquire the form:
\begin{equation}
\label{eq:chi-solution-v2}
\begin{aligned}
\chi_{l}(u;\sigma)&=  \frac{e^{\left(\alpha-\beta\right) u}}{\left[ 2 \cosh u  \right]^{\alpha+\beta} } \\
&\times {}_{2} F_{1} \left( a_{\sigma},b_{\sigma};1+2\alpha; \frac{1}{1+e^{-2 u}}\right),  \\
\chi_{r}(u;\sigma)&=  \frac{e^{\left(\alpha-\beta\right) u}}{\left[ 2 \cosh  u  \right]^{\alpha+\beta} } \\
&\times  {}_{2} F_{1} \left( a_{\sigma},b_{\sigma};1+2\beta; \frac{1}{1+e^{2 u}}\right).
\end{aligned}
\end{equation}
It is implied that for $\alpha$ and $\beta$ defined in Eq.~(\ref{Dirac:alpha-beta}) with $\varepsilon+i 0$, and
${\rm Re}\,\alpha>0$, ${\rm Re}\,\beta>0$.
As for the Schr\"{o}dinger case
the function $\chi_r(u)$ is obtained from $\chi_l(u)$ by the replacement $u\to-u$ and $\alpha\leftrightarrow\beta$.

In analogy with Eq.~(\ref{Wroskian-nonrel}) for the Wronskian, we obtain
\begin{equation}
\label{Wronskian-rel}
\begin{split}
& W_\sigma[\chi_l,\chi_r] \equiv
W[\chi_l(u;\sigma),\chi_r(u;\sigma)] \\
& = - \frac{2\Gamma(1+2\alpha)\Gamma(1+2\beta)}{\Gamma(a_\sigma)\Gamma(b_\sigma)}.
\end{split}
\end{equation}

Thus, substituting the solutions in Eq.~(\ref{eq:chi-solution-v2}) and the Wronskian in Eq.~(\ref{Wronskian-rel}) into
the definition (\ref{G-def}), we construct the Green's function $\bar{G}_\sigma \left(u,u^{\prime}; k, \varepsilon \right)$.
However,  in contrast to the Schr\"{o}dinger  case, we should return to the nondiagonal Green's function
$\bar{G} \left(\mathbf{r},\mathbf{r}^{\prime};\mathcal{E} \right)$ defined by Eq.~(\ref{eq:green-bar-fourier})
with
\begin{equation}
\overline{G}(u,u';k l, \varepsilon)=P\left(\begin{array}{cc}\bar{G}_{+} \left(u,u^{\prime};k l,\varepsilon \right)
&0\\0&G_{-} \left(u,u^{\prime};k l,\varepsilon \right)
\end{array}\right)P.
\end{equation}
The Green’s function $G_{\mathrm{D}} \left(\mathbf{r},\mathbf{r}^{\prime};\mathcal{E} \right)$,
which satisfies Eq.~(\ref{eq:green-def}), is then obtained from Eq.~(\ref{eq:green-v1}).
Therefore, the Green's function $G_{\mathrm{D}}$ reads
\begin{equation}
\label{GF-k-Fourier}
G_{\mathrm{D}} \left(\mathbf{r},\mathbf{r}';\mathcal{E}\right)= \frac{1}{\hbar v_F l} \int\limits_{-\infty}^\infty
\frac{d k l}{2\pi}e^{ik(y-y')} G_{\mathrm{D}} (u,u';kl,\varepsilon ),
\end{equation}
where
\begin{equation}
\label{G-final}
\begin{split}
& G_{\mathrm{D}}(u,u';k,\varepsilon ) = \\ 
& \frac{1}{2}\left[\sigma_0 (\varepsilon-v_0 \tanh u)+ \sigma_y k l-
i \sigma_x\partial_u + \xi \sigma_z \delta\right]\\
& \times
\left(\begin{array}{cc}\bar{G}_{+}+\bar{G}_{-}&\bar{G}_{+}-\bar{G}_{-}\\ \bar{G}_{+}-\bar{G}_{-}
&\bar{G}_{+}+\bar{G}_{-}\end{array}\right) \left(u,u';kl,\varepsilon \right).
\end{split}
\end{equation}
Note that it follows from Eq.~(\ref{eq:green-def}) that the Green's function $G_{\mathrm{D}}$
has a jump discontinuity at $x=x'$:
\begin{equation}
\label{GF-disc}
G_{\mathrm{D}}(x+0,x;k,\mathcal{E})-G_{\mathrm{D}}(x-0,x;k,\mathcal{E})=-\frac{i}{\hbar v_F}\sigma_x.
\end{equation}
This discontinuity occurs in the off-diagonal components of the Green's function, whereas the diagonal components remain continuous.

\subsection{Local and full density of states}
\label{sec:LDOS-GF-Dirac}

Since the Green's function $G_{\mathrm{D}}$ is matrix-valued, the definition of the LDOS (per valley and spin)
differs from Eq.~(\ref{LDOS-nonrel}) and involves taking the trace over the sublattice degrees of freedom:
\begin{equation}
\label{LDOS-Dirac}
\rho_{\mathrm{D}} \left(\mathbf{r}; \mathcal{E}\right) = - \frac{1}{\pi} \mbox{Im} \, {\rm tr}
\left [{G}_{\mathrm{D}}\left(\mathbf{r},\mathbf{r}; \mathcal{E} + i0\right) \right].
\end{equation}
Substituting the Green's function (\ref{GF-k-Fourier}) into Eq.~(\ref{LDOS-Dirac}) and using the continuity of the trace
${\rm tr}\, [G_{\mathrm{D}}(x,x';k,\mathcal{E})]$, which follows directly from Eq.~(\ref{GF-disc}),
we obtain the final expression for the LDOS:
\begin{equation}
\label{LDOS-Dirac-fin}
\begin{split}
\rho_{\mathrm{D}}  (x; \mathcal{E}) =& \frac{1}{\pi\hbar v_F l }
\int_{-\infty}^\infty\frac{dk l}{2\pi}{\rm Im} \sum_{\sigma=\pm}  \Bigl[ \varepsilon - v_0\tanh u   \\
& \left. -i \frac{\sigma}{2} \partial_u\right] \frac{\chi_r (u;\sigma)\chi_l(u;\sigma)}{W_\sigma[\chi_r,\chi_l]},
\end{split}
\end{equation}
where the Wronskian is independent of $u$ and given by Eq.~(\ref{Wronskian-rel}).
Since the LDOS (\ref{LDOS-Dirac-fin}) is also independent of $y$,
the total DOS per unit area,  per valley and spin is given  by
Eq.~(\ref{full-DOS-def}).
As in the Schr\"{o}dinger case, we begin by reproducing the DOS for noninteracting Dirac fermions before turning to the
general case.

\subsubsection{Noninteracting limit}

In the absence of the interaction, $v_0=0$, the left and right solutions (\ref{eq:chi-solution-v2})
become independent of $\sigma$, $\alpha = \beta$, and reduce to
\begin{equation}
\begin{split}
\chi_l(u;\sigma) & =e^{\sqrt{k^2 l^2 + \delta^2 -(\varepsilon+i0)^2} u},\\
\chi_r(u;\sigma) & =e^{-\sqrt{k^2 l^2 +\delta^2 -(\varepsilon+i0)^2} u}.
\end{split}
\end{equation}
Accordingly, the Wronskian (\ref{Wronskian-rel}) simplifies to
$W[\chi_l(u;\sigma),\chi_r(u;\sigma)]= -4 \alpha$ and the equation~(\ref{G-def}) gives
\begin{equation}
\begin{split}
& \bar{G}_\sigma\left(u,u';kl, \varepsilon \right)  =
-\frac{1}{2\sqrt{k^2l^2 + \delta^2 -(\varepsilon+i0)^2}} \\
& \times \exp \left[-\sqrt{k^2l^2 + \delta^2 -(\varepsilon+i0)^2} |u-u'| \right].
\end{split}
\end{equation}
Thus, Eqs.~(\ref{LDOS-Dirac}) and (\ref{LDOS-Dirac-fin}) result in the following LDOS
\begin{equation}
\label{LDOS-Dirac-free1}
\begin{split}
& \rho_{\mathrm{D}}  (\mathbf{r}; \mathcal{E}) =\\
& \frac{1}{\pi^2 \hbar v_F l}\int\limits_{0}^{\sqrt{\varepsilon^2 -\delta^2}} d (k l) \,{\rm Im}\frac{\varepsilon}
{\sqrt{k^2 l^2 + \delta^2 -(\varepsilon+i0)^2}} .
\end{split}
\end{equation}
Taking into account that
$\mbox{Im}\sqrt{k^2l^2 + \delta^2-(\varepsilon+i0)^2}= - \,{\rm sign}(\varepsilon) \sqrt{\varepsilon^2 - \delta^2 -k^2l^2 }$
one recovers the known result for the LDOS (DOS) per valley and spin in gapped graphene
\begin{equation}
\label{LDOS-free-gapped}
\rho_{\mathrm{D}}  (\mathbf{r}; \mathcal{E}) =\frac{|\mathcal{E}|}{2 \pi \hbar^2 v_F^2} \theta (\mathcal{E}^2 - \Delta^2).
\end{equation}

\subsubsection{Full DOS for the large samples, $L \gg l$}

Substituting Eq.~(\ref{LDOS-Dirac-fin}) into
Eq.~(\ref{full-DOS-def}) yields
\begin{equation}
\label{full-DOS-rel1}
\begin{split}
\rho_{\mathrm{D}}  (\mathcal{E})& =\frac{1}{2\pi L\hbar v_F}\sum_{\sigma=\pm}\int\limits_{-\infty}^\infty\frac{dk l}{2\pi}{\rm Im}
\int\limits_{-L/l}^{L/l} du \\
& \left[ \varepsilon -v_0\tanh u  -i \frac{\sigma}{2}\partial_u\right] \frac{\chi_r(u,\sigma)\chi_l(u,\sigma)}{W_\sigma [\chi_r,\chi_l]},
\end{split}
\end{equation}
As in the Schr\"{o}dinger case, we again employ the approach proposed by Faddeev \cite{Faddeev1967,Vega1982PRD,Takhtajan2020RMS},
which allows us to evaluate the spatial integral which contains $\varepsilon -v_0\tanh u$ over $u$
analytically (see Appendix~\ref{sec:Faddeev-trick-rel}).
This makes it possible to obtain the full DOS (per valley and spin) in closed form to leading order in $L/l$:
\begin{equation}
\label{DOS-graphene-inter}
\rho_{\mathrm{D}}  (\mathcal{E}) = \frac{|\mathcal{E} + V_0|+|\mathcal{E}-V_0|}{4\pi\hbar^2 v_F^2 }.
\end{equation}
Clearly, for $V_0 = 0$, the above expression is consistent with Eq.~(\ref{LDOS-free-gapped}) for  $\Delta =0$.
Equation~(\ref{DOS-graphene-inter}) has the same structure as Eq.~(\ref{DOS-large-L}), namely, it is the sum of the free DOS, Eq.~(\ref{LDOS-free-gapped}) with $\Delta =0$, evaluated at the shifted energies  $\mathcal{E}\pm V_0$.
Interestingly, the zero-energy DOS becomes finite and depends on the applied electric field, given by
$\rho_{\mathrm{D}}  (0) =|V_0|/(2\pi\hbar^2 v_F^2)$ as reported in Ref.~\cite{Chaika2025}.
This effect of the in-plane electric field is analogous to that of impurity scattering, which likewise
gives rise to a finite zero-energy DOS \cite{Durst2000PRB}.

\subsection{Constant electric field limit}
\label{sec:E=const-Dirac}

As in Sec.~\ref{sec:E=const}, it is instructive to consider the LDOS in the case of a uniform electric field,  $E= \mbox{const}$.
To calculate the LDOS using Eq.~(\ref{LDOS-Dirac}), we first solve the corresponding Dirac equation 
in Appendix~\ref{sec:Dirac-E=const} and then construct the Green's function in Appendix~\ref{sec:Dirac-LDOS-E=const}. 
The resulting expression for the LDOS is
\begin{subequations}
\label{LDOS-rel-linear}
\begin{align}
\rho_{\mathrm{D}} (x;\mathcal{E}) & = \frac{1}{\pi\hbar v_F l_e} J (\lambda, c ),  \\
\label{lambda-c}
\lambda =  \frac{k^2 l_e^2 + \delta^2}{2}, & \quad \delta = \frac{\Delta}{\mathcal{E}_e}, \quad
c = \frac{x}{l_e} - \frac{\mathcal{E}}{\mathcal{E}_e},
\end{align}
\end{subequations}
where
\begin{equation}
\label{electric-length-energy-rel}
l_e = \left( \frac{\hbar v_F}{e E} \right)^{1/2}, \qquad \mathcal{E}_e = \frac{\hbar v_F}{l_e} =
\sqrt{\hbar v_F e E}
\end{equation}
are the electric length and the corresponding energy scale, respectively.
Note that these definitions differ from their Schr\"{o}dinger  counterparts introduced in
Eq.~(\ref{electric-length-energy-nonrel}). The function $ J (\lambda, c )$ is given by
\begin{equation}
\label{J}
\begin{split}
& J (\lambda, c ) = \int\limits_{-\infty}^\infty \frac{dk  l_e}{2\pi}
\Bigl\{2 e^{-{\pi\lambda}/{2}} \times \\
& \left. {\rm Re}\left[D_{-i\lambda}\left(-\sqrt{2} e^{-i\pi/4} c \right) 
D_{i\lambda}\left(\sqrt{2} e^{i\pi/4} c \right)\right] -1\right\},
\end{split}
\end{equation}
where $D_\nu (z)$ is parabolic cylinder function.
A common feature of the Schr\"{o}dinger  and Dirac LDOS in the $E= \mbox{const}$ case is that
Eqs.~(\ref{LDOS-rel-linear}) and (\ref{LDOS-nonrel-linear}) depend on a single variable $c$,
which combines the coordinate and energy dependences.

In the Schr\"{o}dinger  case, the integral (\ref{I}) involving the squared Airy function can be evaluated in closed form in terms of 
another special function. In contrast, the corresponding integral in the Dirac case, which involves the squared parabolic cylinder function, 
does not appear to admit a similarly simple closed-form expression.
Consequently, Eq.~(\ref{LDOS-rel-linear}) will be studied numerically
in Sec.~\ref{sec:dirac-results}, except for the LDOS at the point $c=u-\varepsilon =0$ ($x= \mathcal{E}/e E$).
In the latter case, it follows from Eq.~(\ref{Dnu-zero}) that
$|D_{i \lambda -1}(0)|^2 = \sinh (\pi \lambda/2)/\lambda$, and  
we obtain the LDOS
\begin{equation}
\label{LDOS-exceptional-point}
\rho_{\mathrm{D}} \left(x=\mathcal{E}/e E,\mathcal{E} \right)=
\frac{(e E)^{1/2}}{\sqrt{2}\pi^2 (\hbar v_F)^{3/2}}
\exp \left( - \frac{\pi \Delta^2}{2 \hbar v_F e E}\right).
\end{equation}
Since the LDOS $\rho_{\mathrm{D}} \left(x=0,\mathcal{E} \right)$ reaches its minimum at $\mathcal{E} =0$
(see Sec.~\ref{sec:dirac-results}), the value of the LDOS at the line $\mathcal{E} = e E x$, given by
Eq.~(\ref{LDOS-exceptional-point}), coincides with the same minimum, because the LDOS depends only on
the single variable $c$.

Obviously, the LDOS given by Eq.~(\ref{LDOS-exceptional-point}) depends on the electric field, whereas in the Schr\"{o}dinger 
case [see Eq.~(\ref{LDOS-exceptional-point-nonrel})] it is independent of the field. This feature distinguishes the Dirac case
from the Schr\"{o}dinger  one and provides an experimentally testable signature.
Note that Eq.~(\ref{DOS-graphene-inter}) describes a similar effect, but as manifested in $\rho_{\mathrm{D}}(\mathcal{E}=0)$
of the full DOS for the Sauter potential, whereas Eq.~(\ref{LDOS-exceptional-point}) applies to a constant electric field.

As a function of $\Delta$, the LDOS given by
Eq.~(\ref{LDOS-exceptional-point}) attains its maximum at $\Delta=0$.
The exponential factor in this equation is reminiscent of the Schwinger exponential factor
governing the rate of charged particle--antiparticle pair production in graphene \cite{Allor2008PRD,Dora2010PRB,Gavrilov2012PRD}.
While the Schwinger mechanism of pair production \cite{Schwinger1951PRev} is associated with vacuum breakdown
in a constant electric field, in the more closely related context of quantum-mechanical tunneling,
the exponent in Eq.~(\ref{LDOS-exceptional-point}) resembles the transmission coefficient obtained
by Sauter \cite{Sauter1931,Sauter1932}.
We note that Ref.~\cite{Josiek2026PRap} uses the term "Sauter--Schwinger effect".
Moreover, in the paper mentioned in the Introduction, Zener
\cite{Zener1934PRSA} calculated the probability per unit time for an electron in a constant electric
field to escape from the lower to the upper energy band, obtaining a similar exponential factor.
Interestingly, in the present work, this exponential factor emerges in a local quantity, namely, the LDOS.

It is again convenient to define the electric length associated with the Sauter potential as
\begin{equation}
\label{electric-length-rel}
l_e = \left( \frac{\hbar v_F l}{V_0} \right)^{1/2},
\end{equation}
Then the dimensionless potential strength defined by Eq.~(\ref{dimensionless-D})
in the Dirac case can be expressed via the ratio of the lengths $l/l_e$
as follows: $v_0 = l^2/l_e^2$
(cf. the Schr\"{o}dinger  case, where, owing to the different definition of the electric length
[Eq.~(\ref{electric-length-nonrel})], we obtained $v_0 = l^3/l_e^3$).
Clearly, the $E= \mbox{const}$ limit is realized for $l \gg l_e$ or $v_0 \gg 1$.
In this semiclassical regime, the corresponding solutions are given by parabolic cylinder functions with
the characteristic length scale $l_e$, rather than by Airy functions as in the Schr\"{o}dinger  case.

\section{Results for the Dirac case}
\label{sec:dirac-results}

\begin{figure}[!htb]
\includegraphics[width=.45\textwidth]{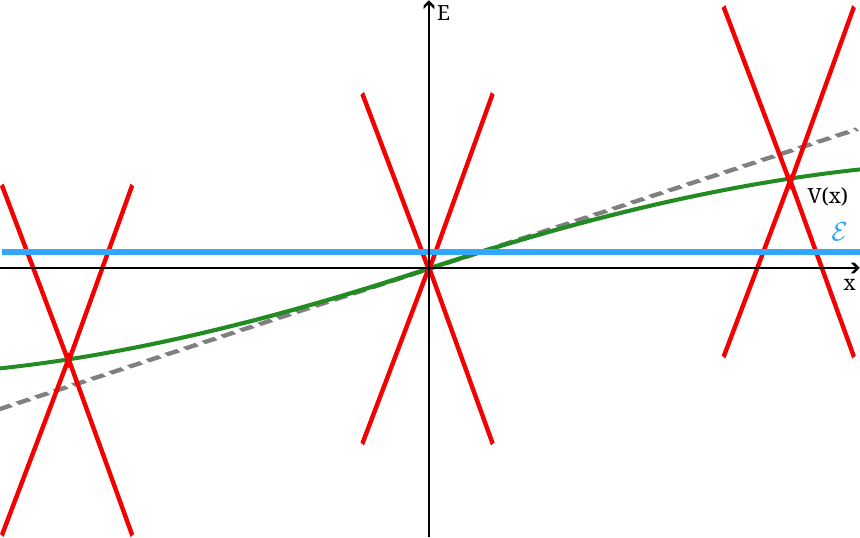}
\caption{Band structure across the Sauter potential (\ref{Sauter}) (green line) and its
linear approximation, Eq.~(\ref{E=const-potential}) (grey dashed line) for the gapless case. The energy of the
electrons is $\mathcal{E}$ (horizontal blue line).  }
\label{fig:band-D}
\end{figure}

The schematic of the potential and the band structure
 for the Dirac electrons is shown in Fig.~\ref{fig:band-D}.
The cases of gapless and gapped graphene are considered in Secs.~\ref{sec:gapless} and \ref{sec:gapped}, respectively.

\subsection{Gapless graphene}
\label{sec:gapless}

\begin{figure*}[!htb]
\includegraphics[width=.9\textwidth]{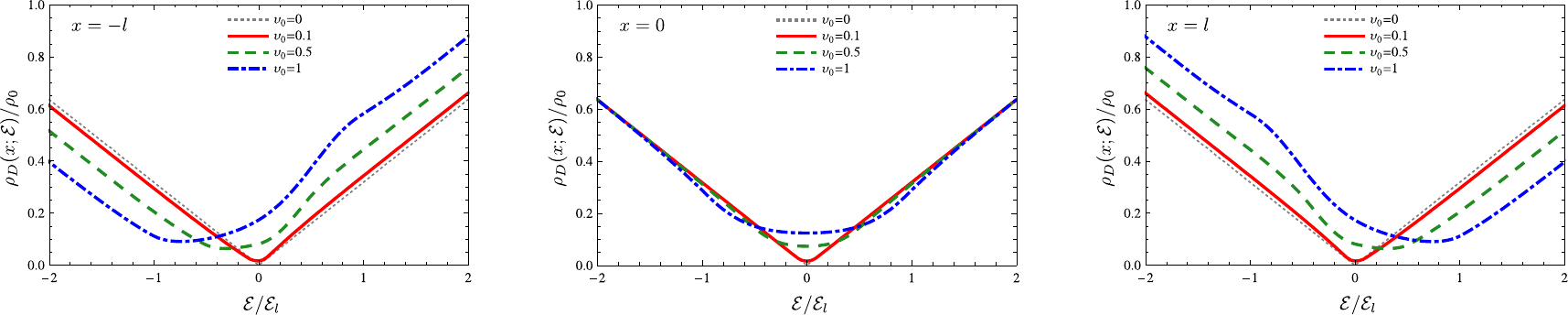}
\caption{The LDOS, $\rho_{\mathrm{D}} (x;\mathcal{E})$ in units of $\rho_0 =(2 \hbar v_F l)^{-1} $, vs energy $\mathcal{E}$ in  units
of $\mathcal{E}_l$, Eq.~(\ref{dimensionless-D}), for $x=-l,0,l$, and  four values of $v_0 \leq 1$. The gap $\delta =0$.
The thin dashed grey line is for $v_0 = 0$.
}
\label{fig:DoS-D1}
\end{figure*}

\begin{figure*}[!htb]
\includegraphics[width=.9\textwidth]{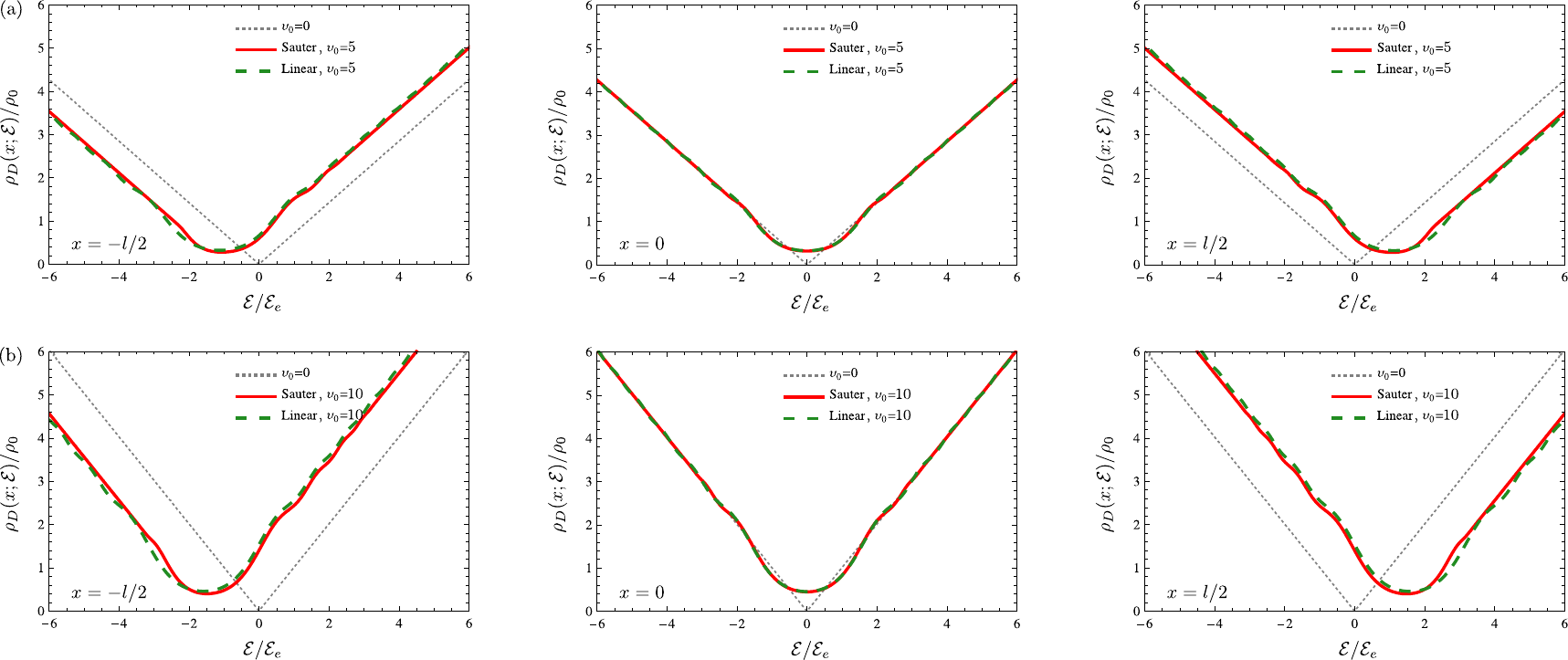}
\caption{The  LDOS, $\rho_{\mathrm{D}} (x;\mathcal{E})$ in units of $\rho_0 =(2 \hbar v_F l)^{-1} $, vs energy $\mathcal{E}$ in  units
of $\mathcal{E}_e $, Eq.~(\ref{electric-length-energy-rel}),
for $x=-l/2,0,l/2$, and $\delta =0$.
The solid red and dashed green curves are for the Sauter and linear potentials, respectively. The
thin dashed grey line is for $v_0 = 0$.
Upper panel (a) $v_0 = 5$. Lower panel (b)  $v_0 = 10$.
}
\label{fig:DoS-D2}
\end{figure*}

In Figs.~\ref{fig:DoS-D1} and \ref{fig:DoS-D2}, we present the LDOS calculated for $v_0 \leq 1$ and $v_0 > 1$,
respectively, in the gapless case, $\Delta =0$.
In particular, Fig.~\ref{fig:DoS-D1} is obtained using Eq.~(\ref{LDOS-Dirac-fin}), whereas in Fig.~\ref{fig:DoS-D2}
the solid red curves are also calculated from Eq.~(\ref{LDOS-Dirac-fin}), while the dashed green
curves are obtained from Eq.~(\ref{LDOS-rel-linear}) with $J (\lambda, c )$ defined by Eq.~(\ref{J}).
Note that for numerical calculations, Eq.~(\ref{LDOS-Dirac-fin}) is more convenient to use than Eq.~(\ref{LDOS-rel-linear}).

In the absence of an external potential ($v_0=0$), the LDOS reduces to that of free graphene [Eq.~(\ref{LDOS-free-gapped})
for $\Delta=0$].
This behavior has been observed experimentally \cite{Andrei2012RPP} and is shown by the thin grey dashed lines in
Figs.~\ref{fig:DoS-D1} and \ref{fig:DoS-D2} for reference.
The LDOS curve $\rho_{\mathrm{D}} (x;\mathcal{E})$ is symmetric with respect to the point $\mathcal{E} =0$ for all values
of the coordinate $x$.
This symmetry arises because, unlike the Schr\"{o}dinger  case, the Dirac spectrum comprises both conduction and valence bands 
[cf. Figs.~\ref{fig:band-S} and \ref{fig:band-D}].
Note that, in the discussion of Klein tunneling, an electron initially in the conduction band is transmitted
through the potential step to the valence band (see Ref.~\cite{Allain2011EPJB} for a detailed discussion).

The other curves with $0 < v_0 \leq 1$ in Fig.~\ref{fig:DoS-D1}, as in Fig.~\ref{fig:DoS-S1} for the Schr\"{o}dinger  case,
correspond to $l \leq l_e$, where the potential varies rapidly.
The LDOS curve $\rho_{\mathrm{D}} (x=0;\mathcal{E})$ remains  symmetric with respect to $\mathcal{E} =0$.
Morevover, the LDOS at $\rho_{\mathrm{D}} (x=0;\mathcal{E}=0)$
becomes finite because an electron from the surrounding regions with $x\lessgtr 0$ can tunnel to
$x=0$, resulting in a finite LDOS there.
This leads to deviations of the LDOS from its free value over the energy range $-V_0 \leq  \mathcal{E} \leq V_0$.
In particular, in the vicinity of $\mathcal{E} =0$, the LDOS exceeds its value in the noninteracting case.
This is consistent with our findings for the DOS, Eq.~(\ref{DOS-graphene-inter}).

For nonzero $x_0$, the LDOS $\rho_{\mathrm{D}} (x_0 \lessgtr 0;\mathcal{E})$
becomes asymmetric about its minimum as a function of energy $\mathcal{E}$.
Its conduction band (right) shoulder is steeper for $x_0<0$,
whereas its valence band (left) shoulder is steeper for $x_0>0$.
This can be understood as a consequence of the fact that, for $x_0<0$,
more states from the valence band are available to the right of $x_0$,
thereby enhancing the conduction band contribution to the LDOS. Conversely, for
$x_0>0$, more states from the conduction band are available to the left of $x_0$,
enhancing the valence band contribution to the LDOS.
As in the Schr\"{o}dinger case, these features are signatures of the fully quantum regime, in which
the step-like character of the potential becomes essential and the energy profile of the LDOS varies
depending on the value of $x$.

The semiclassical regime characterized by $v_0 > 1$ is presented in Fig.~\ref{fig:DoS-D2}.
A comparison of the solid red and dashed green curves shows that the LDOS obtained from the exact solution of the Sauter problem, Eq.~(\ref{LDOS-Dirac-fin}), agrees reasonably well with that computed using Eq.~(\ref{LDOS-rel-linear})
for the linear potential, Eq.~(\ref{E=const-potential}), even for the relatively small value $v_0 =5$.
The best agreement is obtained at $x=0$, corresponding to the center of the approximately
linear region of the Sauter potential.

As discussed in Sec.~\ref{sec:schroedinger-results}, another characteristic feature
of the semiclassical regime is the oscillatory behavior of the LDOS. The LDOS
in Fig.~\ref{fig:DoS-D2} also exhibits oscillations, but their amplitude is much smaller
than in the  Schr\"{o}dinger case. At $x=0$, it approaches the free Dirac-electron value
as $v_0\to 0$, indicated by the thin black dashed line.

We also note that the energy in Fig.~\ref{fig:DoS-D2} is measured in units of the electric
energy scale $\mathcal{E}_e = \hbar v_F/l_e$. Consequently, increasing $v_0$ extends
the oscillatory behavior over a wider energy $\mathcal{E}$ range. Recall also that,
at the same value of $v_0$, the Dirac case, for which $l/l_e=v_0^{1/2}$, corresponds to
a larger value of $l/l_e$ than the Schr\"{o}dinger case, for which $l/l_e=v_0^{1/3}$.

In a uniform electric field all points along the $x$ axis are equivalent.
Therefore, the symmetry between the valence and conduction branches of the LDOS,
which in the quantum limit is observed only at $x=0$, should be present for all values of $x$.
Formally, this follows from the aforementioned fact that the LDOS in Eq.~(\ref{LDOS-rel-linear})
depends on a single variable, $c$.
This behavior is indeed observed for the green dashed curves in Fig.~\ref{fig:DoS-D2}.
In contrast, the exact solution for the Sauter potential does not exhibit this symmetry for $x \neq 0$.
Consequently, at $x=\pm l/2$, closer to the boundaries of the approximately linear region of the Sauter potential, the
agreement between the exact and semiclassical solutions progressively deteriorates.

\subsection{Gapped graphene}
\label{sec:gapped}

\begin{figure*}[!htb]
\includegraphics[width=.9\textwidth]{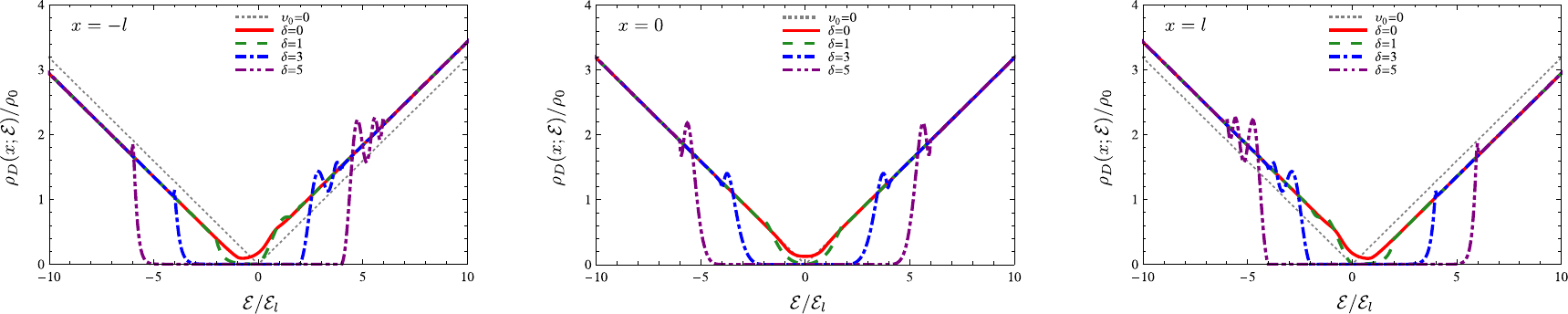}
\caption{Te LDOS, $\rho_{\mathrm{D}} (x;\mathcal{E})$ in units of $\rho_0=(2 \hbar v_F l)^{-1} $, vs energy
$\mathcal{E}$ in  units
of $\mathcal{E}_l$, Eq.~(\ref{dimensionless-D}), for $x=-l,0,l$, $v_0 =1$,
and  four values of $\delta =0,1,3,5$. 
}
\label{fig:DoS-D3}
\end{figure*}

\begin{figure*}[!htb]
\includegraphics[width=.9\textwidth]{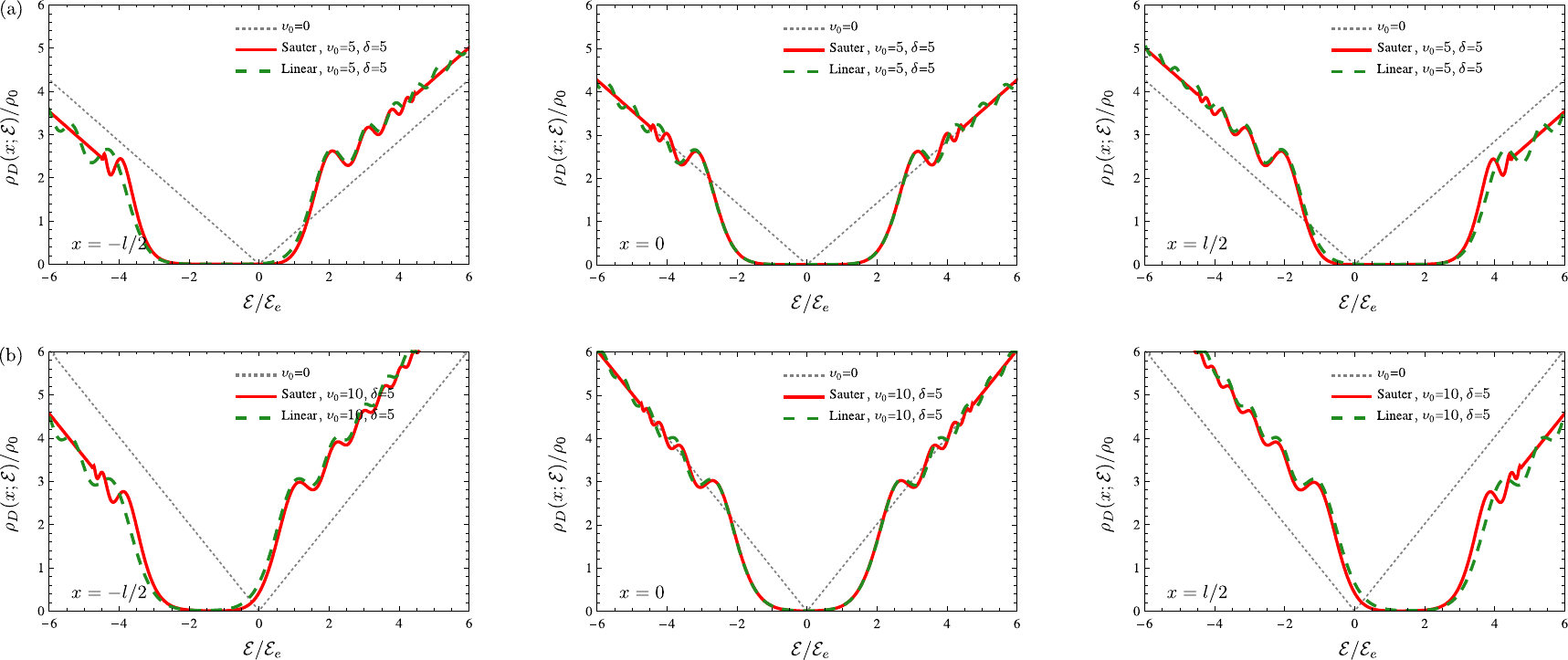}
\caption{The  LDOS, $\rho_{\mathrm{D}} (x;\mathcal{E})$ in units of $\rho_0 = (2 \hbar v_F l)^{-1} $, 
vs energy $\mathcal{E}$ in  units of $\mathcal{E}_e $, Eq.~(\ref{electric-length-energy-rel}),
for $x=-l/2,0,l/2$, and $\delta =5$.
The solid red and dashed green curves are for the Sauter and linear potentials, respectively.  
Upper panel (a) $v_0 = 5$. Lower panel (b)  $v_0 = 10$.
  }
\label{fig:DoS-D4}
\end{figure*}

In Figs.~\ref{fig:DoS-D3} and \ref{fig:DoS-D4}, we present the LDOS calculated for $v_0 = 1$ and $v_0 > 1$,
respectively, in the gapped case, $\Delta \neq 0$. As in the gapless case,
Fig.~\ref{fig:DoS-D3} is obtained using Eq.~(\ref{LDOS-Dirac-fin}), whereas in Fig.~\ref{fig:DoS-D4}
the solid red curves are also calculated from Eq.~(\ref{LDOS-Dirac-fin}), while the dashed green
curves are obtained from Eq.~(\ref{LDOS-rel-linear}).
The thin grey dashed straight lines in Figs.~\ref{fig:DoS-D3}
and \ref{fig:DoS-D4} serve as references for comparison, corresponding to
$v_0 = 0$ and $\delta =0$.
The other curves Fig.~\ref{fig:DoS-D3} are for $v_0 =1$ 
and  four values of the gap $\delta$.
Comparing the curves for $\delta=0$ (solid red line) and finite values of $\delta$,
we observe that the LDOS is depleted inside the gap. This is consistent with Eq.~(\ref{LDOS-exceptional-point})
evaluated at $x=\mathcal{E}/eE$, although this equation was derived for the uniform field case ($E=\mathrm{const}$),
which is a better approximation to the situation shown in Fig.~\ref{fig:DoS-D4}.

At $x=0$, we also observe the development of peak-dip structures as $\delta$ increases up to $\delta=3$.
These structures can be attributed to the contribution of states available above the gap edges in the surrounding regions
with $x\lessgtr 0$, which propagate into the central region and contribute to the LDOS at $x=0$.
As already shown in Fig.~\ref{fig:DoS-D1}, for nonzero $x_0$, the LDOS $\rho_{\mathrm{D}}(x_0\lessgtr 0;\mathcal{E})$ becomes
asymmetric about its minimum as a function of energy $\mathcal{E}$.
The asymmetry is also reflected in the different numbers of peak-dip structures on the two shoulders of the LDOS.

Finally, the semiclassical regime characterized by $v_0 > 1$ is presented in Fig.~\ref{fig:DoS-D4}.
As in the corresponding limit considered in Sec.~\ref{sec:gapless}, the LDOS exhibits oscillatory behavior, but
the oscillations have a larger amplitude than in the gapless case. For the linear potential, the oscillations gradually
decay with increasing energy, whereas for the Sauter potential, they disappear once the energy exceeds the range of the
potential.
The discussed above symmetry between the valence and conduction branches of the LDOS for the linear potential
is indeed seen for all values of $x$.

\section{Summary}
\label{sec:summary}

To conclude, our results reveal a clear distinction between the LDOS of two-dimensional Schr\"{o}dinger and Dirac 
electrons in Sauter and linear electrostatic potentials. Although the LDOS is a local quantity and is not directly 
associated with Klein tunneling or interband Zener tunneling, the two-band nature of these processes is 
also reflected in its behavior.

The origin of this distinction can be understood by comparing the Schr\"{o}dinger equation (\ref{eq:Hamiltonian-def-S}) 
for a linear potential (\ref{E=const-potential}) with Eq.~(\ref{inverse-oscillator}), which describes Dirac electrons 
in the same potential. The latter takes the form of a Schr\"{o}dinger-like equation for one spinor component
with an inverted harmonic-oscillator potential. 
The inverted oscillator acts as a barrier, giving rise to continuous scattering states and allowing for barrier penetration. 
Tunneling through the $-(u-\varepsilon)^2$  barrier corresponds to transitions between positive-energy (electron) and 
negative-energy (hole) states, a process known as  Klein-Zener tunneling. The same underlying mechanism 
is responsible for the Schwinger effect, namely, spontaneous electron-positron pair production in strong electric fields, 
and its solid-state analogue, Zener breakdown in semiconductors.
In particular, interband tunneling gives rise to a finite LDOS at the Dirac point in the presence of in-plane electric field.
It is worthwhile to verify it experimentally.  

The behavior of the wave functions and the LDOS depends on the ratio of two characteristic length scales:
the length $l$, which characterizes the spatial scale over which the Sauter potential varies,
and the electric length $l_e$, which determines the scale over which the wave function bends in the electric field.
We consider both the regime $l\lesssim l_e$, in which the step-like character of the potential is essential, 
and the regime $l\gg l_e$, which corresponds to a nearly uniform electric field.

The investigation of the role played by an in-plane electric field is important for a better understanding
of ultrathin GaAs solar cells \cite{Eerden2020Photo}. The use of graphene in photovoltaic applications
presents a particular challenge because, in contrast to conventional semiconductors, graphene has no intrinsic band gap.
It has been suggested in \cite{Josiek2026PRap} that an appropriate combination of an in-plane electrostatic potential
and a constant perpendicular magnetic field could facilitate photovoltaic applications of graphene.
Recent advances in scanning tunneling potentiometry further enable experimental studies of graphene structures
with spatially varying electrostatic potentials \cite{Krebs2025PRL}. We therefore hope that the phenomena described
in the present work are within the reach of current experimental techniques.

\section*{Acknowledgements}

This work was supported by the Swiss National Science Foundation through the
Ukrainian-Swiss Joint research project ``Transport and thermodynamic phenomena
in low-dimensional materials with flat bands''
(Grant No. IZURZ2\_224624).
S.G.Sh. was supported in part by the Simons Foundation International (Grant SFI-PD-COE-00032628).
S.G.Sh. and V.P.G. would like to thank A.A.~Herasymchuk
for participating in this work at its initial stage.
The authors would like to express their gratitude to L.A.~Ponomarenko
for insightful discussions.

\appendix

\section{Derivation of the full DOS}
\label{sec:Faddeev-trick}

\subsection{Schr\"{o}dinger  case}
\label{sec:Faddeev-trick-nonrel}

Here we follow Ref.~\cite{Vega1982PRD} and consider the functions $\chi_r(x,\varepsilon)$
and $\chi_l(x,\bar\varepsilon)$ with different energies $\varepsilon$ and $\bar\varepsilon$, respectively.
Using the differential equation (\ref{homogeneouseq:chi}) for the corresponding functions,
one obtains the identity
\begin{equation}
\label{idetity-S1}
\frac{d}{du}W[\chi_l(u,\varepsilon),\chi_r(u,\bar{\varepsilon})]
=(\varepsilon-\bar{\varepsilon})\chi_l(u,\varepsilon)\chi_r(u,\bar{\varepsilon}).
\end{equation}
Differentiating Eq.~(\ref{idetity-S1}) with respect to either $\varepsilon$ or $\bar{\varepsilon}$,  and then
setting $\varepsilon = \bar{\varepsilon}$, yields
\begin{equation}
\label{idetity-S2}
\chi_l(u,\varepsilon)\chi_r(u,\varepsilon)=\frac{d}{du}W[\dot{\chi}_l,\chi_r]=-\frac{d}{du}W[\chi_l,\dot{\chi}_r],
\end{equation}
where the dot means $\varepsilon$-derivative.
The last identity allows the integral over $u$ in Eq.~(\ref{full-DOS-1}) to be evaluated:
\begin{equation}
\label{int}
\begin{split}
& \int\limits_{-L/l}^{L/l} du \frac{\chi_l(u)\chi_r(u)}{W[\chi_l,\chi_r]}
= \partial_\varepsilon \ln W[\chi_l,\chi_r] \\
& -\frac{W[\chi_l,\dot{\chi}_r](u=L/l)+W[\dot{\chi}_l,\chi_r](u=-L/l)}{W[\chi_l,\chi_r]},
\end{split}
\end{equation}
where we used the relation
\begin{equation}
\label{W-derivatie}
\partial_\varepsilon W[\chi_l,\chi_r]=W[\dot{\chi}_l,\chi_r]+W[\chi_l,\dot{\chi}_r]
\end{equation}
and the fact that the Wronskian $W[\chi_r(u),\chi_l(u)]$
is independent of $u$, whereas the Wronskians involving $\dot{\chi}_{l,r}$
depend on $u$.

We restrict our analysis to the limit of a large sample, $L \gg l$.
In this case the term $\partial_\varepsilon  W[\chi_l,\chi_r] $
is independent of $L$, and can therefore be omitted in Eq.~(\ref{full-DOS-1}), since it does not contribute
as $L \to \infty$. Using the asymptotics of the solutions $\chi_{l,r}(u)$, Eq.~(\ref{solutions-nonrel}),
we obtain that
\begin{equation}
\label{asympt-for-DOS}
\begin{split}
& -\frac{W[\chi_l,\dot{\chi}_r](u=L/l)+W[\dot{\chi}_l,\chi_r](u=-L/l)}{W[\chi_l,\chi_r]} \\
& = \frac{2L}{l} (\dot{\alpha} + \dot{\beta}).
\end{split}
\end{equation}
Thus using asymptotics of the functions $\chi_{l,r}$
in the leading order to $L/l$ we arrive at Eq.~(\ref{DOS-large-L}).

\subsection{Dirac case}
\label{sec:Faddeev-trick-rel}

Our goal is to evaluate the spatial integral over $u$ of the term containing $\varepsilon-v_0\tanh u$ in Eq.~(\ref{full-DOS-rel1}).
To this end, we follow the original approach proposed by Faddeev \cite{Faddeev1967} (see also Ref.~\cite{Takhtajan2020RMS}).
Specifically, we consider the homogeneous equation corresponding to Eq.~(\ref{eq:G-bar-main-diag}) for the functions
$\chi_{l}(u;\sigma)$ and $\chi_{r}(u;\sigma)$:
\begin{equation}
\label{chi-lr}
-\chi''_{r,l} (u) = \left[ (\varepsilon -v_0\tanh u)^2-\frac{i v_0\sigma}{\cosh^2u}-k^2l^2 \right]\chi_{r,l}(u),
\end{equation}
We restrict ourselves to the case $\xi =1$, and set $\delta =0$.
Differentiating the above equation with respect to $\varepsilon$ gives
\begin{equation}
\label{identity-chi}
\begin{split}
& -{\dot \chi}''_{r,l} (u)= \left[(\varepsilon - v_0\tanh u)^2-
\frac{i v_0\sigma}{\cosh^2u}-k^2l^2 \right]{\dot\chi}_{r,l}(u) \\
& + 2 (\varepsilon - v_0\tanh u)\chi_{r,l} (u),
\end{split}
\end{equation}
where, as above, the dot denotes differentiation with respect to $\varepsilon$.

Multiplying the above equation for $\chi_{r}$ by  $\chi_l$ and Eq.~(\ref{chi-lr}) for
$\chi_l$ by ${\dot \chi}_r$, and then subtracting the latter from the former, we obtain the identity
\begin{equation}
\label{identity-1}
\begin{split}
& 2(\varepsilon -v_0\tanh u)\chi_r\chi_l={\dot\chi}_r\chi''_l-{\dot\chi}_r''\chi_l \\
& =\frac{d}{du}W[{\dot\chi}_r,\chi_l] 
= -\frac{d}{du}W[{\chi}_r, \dot \chi_l] .
\end{split}
\end{equation}

An alternative derivation of the identity (\ref{identity-1}) follows the approach of Ref.~\cite{Vega1982PRD}, described in Appendix~\ref{sec:Faddeev-trick-nonrel}. Specifically, one considers the functions
$\chi_r(u,\varepsilon)$ and $\chi_l(u,\bar\varepsilon)$ corresponding to different energies,
$\varepsilon$ and $\bar\varepsilon$.
Using the differential equations (\ref{chi-lr}), one then obtains
\begin{equation}
\label{identity-2}
\begin{split}
& \frac{d}{du}W[\chi_r(u,\varepsilon),\chi_l(u,\bar\varepsilon)] \\
& = 2(\varepsilon-\bar\varepsilon)\left(\frac{\varepsilon+\bar\varepsilon}{2}-v_0\tanh u\right)
\chi_r(u,\varepsilon)\chi_l(u,\bar\varepsilon).
\end{split}
\end{equation}
Differentiating Eq.~(\ref{identity-2}) with respect to either  $\varepsilon$ or $\bar{\varepsilon}$,
and then setting $\varepsilon = \bar{\varepsilon}$, we again obtain the identity (\ref{identity-1}).

With the aid of this identity, the following integral can be expressed in terms of the asymptotic values of the functions
$\chi_r$ and $\chi_l$:
\begin{equation}
\label{main-integral}
\begin{split}
&\int_{-L/l}^{L/l} du\frac{2(\varepsilon-v_0\tanh u)\chi_r(u)\chi_(u)}{W[\chi_r(u),\chi_l(u)]}
=-\partial_\varepsilon \ln W[\chi_r,\chi_l]   \\
&+\frac{W[{\dot\chi}_r,\chi_l](u=L/l)+W[{\chi_r,{\dot\chi}}_l](u=-L/l)}{W[\chi_r,\chi_l]},
\end{split}
\end{equation}
where, as in the derivation of Eq.~(\ref{int}), the relation (\ref{W-derivatie}) has been used.
The integral in Eq.~(\ref{main-integral}) can now be used to perform the $u$-integration in the expression for
the full DOS, Eq.~(\ref{full-DOS-rel1}):
\begin{equation}
\label{full-DOS-rel2}
\begin{split}
\rho(\mathcal{E})&=\frac{1}{4\pi\hbar v_F L}\sum_{\sigma=\pm}\int\limits_{-\infty}^\infty\frac{dk l}{2\pi}{\rm Im}
\Bigl[- \partial_\varepsilon\ln W_\sigma [\chi_r,\chi_l] \\
&
\left. +
\frac{W_\sigma[\dot{\chi}_r,\chi_l]| (u=L/l)+W_\sigma[\chi_r,\dot{\chi}_l]| (u=-L/l)}{ W_\sigma[\chi_r,\chi_l]}
\right. \\
&\left.-i \sigma\frac{\chi_r(u,\sigma)\chi_l(u,\sigma)\big|^{u=L/l}_{u=-L/l}}{W_\sigma[\chi_r,\chi_l]}\right].
\end{split}
\end{equation}

We consider the limit of a large sample, $L \gg l$. It can be verified that
the last term of Eq.~(\ref{full-DOS-rel2}) does not contribute to the leading order in $L/l$.
As in Appendix~\ref{sec:Faddeev-trick-nonrel}, in this limit, the first term, $\partial_\varepsilon  W_\sigma[\chi_l,\chi_r] $,
is independent of $L$ and therefore does not contribute to Eq.~(\ref{full-DOS-rel2}) as $L \to \infty$.
Likewise, the contribution of the second term is given by Eq.~(\ref{asympt-for-DOS}), where the
parameters $\alpha$ and $\beta$ are defined by Eq.~(\ref{Dirac:alpha-beta}).
Thus, to leading order in  $L/l$, the full DOS in Eq.~(\ref{full-DOS-rel2}) is given by the following integral:
\begin{equation}
\begin{split}
\rho_{\mathrm{D}} (\mathcal{E})& =\frac{1}{2\pi\hbar v_F l}\int\limits_{-\infty}^\infty
\frac{dk l}{2\pi}{\rm Im}  \left[\frac{\varepsilon+v_0}{\sqrt{k^2 l^2-(\varepsilon+v_0+i0)^2}} \right. \\
& \left. +\frac{\varepsilon-v_0}{\sqrt{k^2 l^2-(\varepsilon-v_0+i0)^2}}\right].
\end{split}
\end{equation}
Thus, in analogy with Eq.~(\ref{LDOS-Dirac-free1}), we obtain
\begin{equation}
\rho_{\mathrm{D}} (\mathcal{E})=\frac{|\varepsilon+v_0|+|\varepsilon-v_0|}{4\pi\hbar v_F l}.
\end{equation}
Upon restoring the dimensional parameters, this expression reduces to Eq.~(\ref{DOS-graphene-inter}).

\section{Solution of the Dirac equation in the constant electric field}
\label{sec:Dirac-E=const}

For the Hamiltonian (\ref{eq:Hamiltonian-def}) in the linear potential $V(x) = e E x$,
the stationary Dirac equation
\begin{equation}
(\mathcal{E}-H_{\mathrm{D}})\Psi(\mathbf{r})=0
\end{equation}
reduces, upon substituting the ansatz
\begin{equation}
\Psi(\mathbf{r})= e^{i k y} \Psi(x) =
e^{i k y}\left(\begin{array}{c}\psi_1(x)\\ \psi_2(x)\end{array}\right)
\end{equation}
to the following dimensionless equation for the spinor components $\psi_1(x)$ and $\psi_2(x)$:
\begin{equation}
\label{eq:Dirac-E-const}
\left(\begin{array}{cc}-u+\varepsilon-\xi\delta&i\partial_u+ikl_e\\ i\partial_u-ikl_e&-u+\varepsilon+\xi\delta\end{array}\right)\left(\begin{array}{c}\psi_1(u)\\ \psi_2(u)\end{array}\right)=0.
\end{equation}
Here $u = x/l_e$, $\varepsilon = \mathcal{E}/\mathcal{E}_e$ and the electric length and energy
are defined by Eq.~(\ref{electric-length-energy-rel}).
The solutions of Eq.~(\ref{eq:Dirac-E-const}) belong to the continuous spectrum, with the spectral parameter $\varepsilon$
entering in combination with $u$, just as in the Schr\"{o}dinger equation for a constant electric field.

Defining the spinor $\Phi(u) = P \Psi(u) $, where $P$ is given by Eq.~(\ref{eq:P-transform-def}),
and multiplying Eq.~(\ref{eq:Dirac-E-const}) from the left by P, we obtain
\begin{equation}
\label{Dirac-phi-variables}
\left(\begin{array}{cc}i\partial_u-u+\varepsilon&-i kl_e-\xi\delta\\ik l_e -\xi\delta&-i\partial_u-u+\varepsilon\end{array}\right)\left(\begin{array}{c}\phi_1(u)\\ \phi_2(u)\end{array}\right)=0.
\end{equation}

Eliminating $\phi_2$ in favor of $\phi_1$
\begin{equation}
\label{phi2-through-phi1}
\phi_2(u)=\frac{i\partial_u-u+\varepsilon}{i kl_e+\xi\delta}\phi_1(u),
\end{equation}
we arrive at the following second-order differential equation for $\phi_1(u)$:
\begin{equation}
\label{inverse-oscillator}
\left[-\frac{d^2}{du^2}-(u-\varepsilon)^2+k^2l^2_e+\delta^2-i\right]\phi_1(u)=0.
\end{equation}
This equation has the form of a Schr\"{o}dinger-like equation with an inverted harmonic-oscillator potential (see the
discussion in Sec.~\ref{sec:summary}).

We express the solutions of the above equation in terms of the parabolic cylinder functions $D_{-i\lambda-1}(z)$ and
$D_{i\lambda}(-iz)$, using Eq.~(8.2.5) of Ref.~\cite{bateman1953higher}. Substituting these expressions into 
Eq.~(\ref{phi2-through-phi1}) and applying the recurrence relation (12.8.3) of Ref.~\cite{NIST:2010:book}, with 
$D_\nu(z) = U(-1/2-\nu,z)$, we obtain the two linearly independent solutions
\begin{equation}
\label{two-independent-spinors}
\begin{split}
\Phi_l(u) & =\left(\begin{array}{c}D_{-i\lambda-1}(z)\\ \frac{\sqrt{2}e^{i\pi/4}}{ikl_e+\xi\delta}D_{-i\lambda}(z)\end{array}\right), \\
\Phi_r(u) & = \left(\begin{array}{c}D_{i\lambda}(-iz)\\ - \lambda\frac{\sqrt{2}e^{i\pi/4}}{ikl_e+\xi\delta}D_{i\lambda-1}(-iz)\end{array}\right),
\end{split}
\end{equation}
where  
\begin{equation}
\label{arguments}
z=-\sqrt{2}(u-\varepsilon)e^{-i\pi/4}, \qquad -i z=\sqrt{2}(u-\varepsilon)e^{i\pi/4}, 
\end{equation}
and $\lambda$ is defined by Eq.~(\ref{lambda-c}).

The  solutions  (\ref{two-independent-spinors}) exhibit oscillatory behavior, with the leading asymptotic
term given by
\begin{equation}
\label{two-independent-spinors-asymp}
\begin{split}
& \Phi_l\sim e^{i(u-\varepsilon)^2/2}, \qquad  u\to-\infty, \\
& \Phi_r\sim e^{-i(u-\varepsilon)^2/2}, \qquad  u\to+\infty
\end{split}
\end{equation}
These asymptotic forms follow from $D_\nu(x)\sim x^\nu e^{-x^2/4}$. With the prescription 
$\varepsilon\to\varepsilon+i0$, one can readily verify that $\Phi_l(u)$ and  $\Phi_r(u)$ are square-integrable at 
$u\to-\infty$ and $u\to+\infty$, respectively. They therefore constitute the corresponding Weyl–Titchmarsh solutions.

To verify that $\Phi_l(u)$ and  $\Phi_r(u)$ are linearly independent, we calculate their Wronskian, defined as
the determinant of the matrix formed by the spinors (\ref{two-independent-spinors}):
\begin{equation}
\label{Wronskian-rel-E=const}
\begin{split}
& W[\Phi_l,\Phi_r]= -\frac{\sqrt{2}e^{i\pi/4}}{ikl_e+\xi\delta} \times \\
& \left[\lambda D_{-i\lambda-1}(z)D_{i\lambda-1}(-iz)+D_{-i\lambda}(z)D_{i\lambda}(-iz)\right].
\end{split}
\end{equation}
Since the Wronskian of this system is independent of $u$, it is convenient to evaluate it at
$u=-\varepsilon$ (corresponding to $z=0$), where Eq.~(12.2.6) of Ref.~\cite{NIST:2010:book} gives
\begin{equation}
\label{Dnu-zero}
D_\nu(0)=\frac{2^{\nu/2}\sqrt{\pi}}{\Gamma\left(\frac{1-\nu}{2}\right)}.
\end{equation}
Substituting this value into the Wronskian (\ref{Wronskian-rel-E=const}), we obtain
\begin{equation}
\label{Wronskian-Dirac-lin}
W[\Phi_l,\Phi_r]=-\frac{\sqrt{2}e^{i\pi/4}}{ikl_e+\xi\delta}e^{\pi\lambda/2}.
\end{equation}

This approach is simpler than using the representation in Eq.~(\ref{LDOS-via-WF}), since the Dirac case 
requires considering two linearly independent solutions, whereas only one relevant solution in terms of $\mbox{Ai}$
is needed in the Schr\"{o}dinger  case.

\section{LDOS in the $E = \mbox{const}$ regime for the Dirac case}
\label{sec:Dirac-LDOS-E=const}

The corresponding generalization of Eq.~(\ref{LDOS-via-WF}) to the Dirac case requires
two independent normalized scattering solutions, whereas only one relevant solution, 
expressed in terms of the Airy function $\mathrm{Ai}$, is needed in the Schr\"{o}dinger  case.
Thus below we calculate the LDOS using its Green-function representation, 
Eq.~(\ref{LDOS-Dirac}).

Since the wave functions $\Phi_{l,r}$ , obtained in Appendix~\ref{sec:Dirac-E=const}, are related to $\Psi_{l,r}$  through 
the transformation $\Psi_i = P \Phi_{l,r}$, with $P$ defined in Eq.~(\ref{eq:P-transform-def}), the LDOS can be expressed in 
terms of the Green's function $G(u,u';kl_e,\varepsilon)$ corresponding to Eq.~(\ref{Dirac-phi-variables})
as follows [cf. Eq.~(\ref{eq:ldos-electric-main-explicit-S})]
\begin{equation}
\label{LDOS-Phi}
\rho_{\mathrm{D}}(x;\mathcal{E})=-\frac{1}{\pi\hbar v_F}\int_{-\infty}^\infty\frac{dk}{2\pi}\mbox{Im} \, {\rm tr} [G(u,u;kl_e,\varepsilon)].
\end{equation}

This Green's function satisfies the following equation
\begin{equation}
\label{Dirac-Phi-GF}
\left(\begin{array}{cc}i\partial_u-u+\varepsilon&-i kl_e-\xi\delta\\ik l_e -\xi\delta&-i\partial_u-u+\varepsilon\end{array}\right)
G(u,u';kl_e,\varepsilon)=\delta(u-u').
\end{equation}

The matrix Green’s function for a first-order system of linear one-dimensional differential equations can be constructed in
terms of two linearly independent solutions (Weyl-Titchmarch solutions) of the corresponding homogeneous system,
satisfying the appropriate boundary conditions at the left and right endpoints, respectively  \cite{Naimark:book,LevitanSargsjan1991}.
Thus, the Green’s function $G(u,u';kl_e,\varepsilon)$ is constructed from left and right moving spinors (\ref{two-independent-spinors}) 
according to a rule:
\begin{equation}
\label{GF-spinor-def}
\begin{split}
& G(u,u';kl_e,\varepsilon)=\frac{i}{W[\Phi_l,\Phi_r]} \\
& \left[\Phi_l(u)\otimes \Phi_r^{T}(u')\theta(u'-u)+\Phi_r(u)\otimes \Phi_l^{T} (u')\theta(u-u')\right]\sigma_x,
\end{split}
\end{equation}
where $W[\Phi_l,\Phi_r]$ is the Wronskian given by Eq.~(\ref{Wronskian-Dirac-lin}), $\otimes$ and $T$
denote outer product and transpose, respectively. 
The discontinuity of the Green's function $G_{\mathrm{D}}(x,x';k,\mathcal{E})$
at $x=x'$ expressed by Eq.~(\ref{GF-disc}) transforms to the following condition
\begin{equation}
G(u+0,u;kl_e,\varepsilon)-G(u-0,u;kl_e,\varepsilon)=-i\sigma_z.
\label{disc-GF-rotated}
\end{equation}

Substituting the Green's function from Eq.~(\ref{GF-spinor-def}), expressed in terms of the solutions (\ref{two-independent-spinors}) and the Wronskian (\ref{Wronskian-Dirac-lin}), into Eq.~(\ref{LDOS-Phi}), we obtain
\begin{equation}
\label{LDOS-Dirac-1}
\begin{split}
& \rho_{\mathrm{D}}(x;\mathcal{E})=\frac{1}{2\pi^2\hbar v_F}\int_{-\infty}^\infty{dk}\,e^{-\pi\lambda/2} \times \\
& {\rm Re}\left[D_{-i\lambda}(z)D_{i\lambda}(-iz)-
\lambda D_{-i\lambda-1}(z)D_{i\lambda-1}(-iz)\right].
\end{split}
\end{equation}

The last expression can be further simplified using the identity
\begin{equation}
\label{useful-identity}
D_{-i\lambda}(z)D_{i\lambda}(-iz)+\lambda D_{-i\lambda-1}(z)D_{i\lambda-1}(-iz)=e^{\pi\lambda/2},
\end{equation}
which follows from parabolic cylinder function identity
\begin{equation}
\label{D-identity}
D_\nu(z)D_{-\nu}(-iz)+i\nu D_{\nu-1}(z)D_{-\nu-1}(-iz)=e^{i\pi\nu/2},
\end{equation}
upon setting $v = - i \lambda$. 
Equation~(\ref{D-identity}) is a direct consequence of the Wronskian for parabolic cylinder functions
(see Eq.~(12.2.12) of Ref.~\cite{NIST:2010:book})
\begin{align}
\label{Wronskian-D}
W_z[D_\nu(z),D_{-\nu-1}(-i z)]=i e^{i\pi\nu/2},
\end{align}
and relation (12.8.3) of  Ref.~\cite{NIST:2010:book} for their derivatives.
Note that the Wronskian in Eq.~(\ref{Wronskian-Dirac-lin}) can also be obtained using the identity (\ref{useful-identity}).
Finally, using this identity, we rewrite
\begin{equation}
\label{D-identity1}
\begin{split}
&{\rm Re}\left[D_{-i\lambda}(z)D_{i\lambda}(-iz)-
\lambda D_{-i\lambda-1}(z)D_{i\lambda-1}(-iz)\right] \\
&=2{\rm Re}\left[D_{-i\lambda}(z)D_{i\lambda}(-iz)\right]-e^{\pi\lambda/2}.
\end{split}
\end{equation} 
Thus, the identity above allows us to reduce the LDOS in Eq.~(\ref{LDOS-Dirac-1}) to the 
final result given by Eqs.~(\ref{LDOS-rel-linear}) and (\ref{J}).

An alternative representation of Eq.~(\ref{LDOS-Dirac-1}) can be derived
using the connection formula (8.2.8) of Ref.~\cite{bateman1953higher},
\begin{equation}
D_\nu(z)=e^{i\pi\nu}D_\nu(-z)+\frac{\sqrt{2\pi}}{\Gamma(-\nu)}e^{i\pi(\nu+1)/2}D_{-\nu-1}(-i z),
\end{equation}
which is valid for arbitrary $z$, together with the conjugation property
\begin{equation}
\label{conjugate}
\overline{D_\nu(z)}=D_{\overline{\nu}}(\overline{z}) .
\end{equation}
Setting $\nu=-i\lambda$ and noting that the arguments of the parabolic cylinder
functions involved, given by Eq.~(\ref{arguments}), satisfy the special-ray
condition $-iz=-\overline{z}$, we obtain
\begin{align}
2 {\rm Re} & \left[D_{-i\lambda}(z)D_{i\lambda}(-iz)-
\lambda D_{-i\lambda-1}(z)D_{i\lambda-1}(-iz)\right] \nonumber \\
 = & e^{-\pi\lambda}\left\{ \left| D_{i\lambda}\left(-iz\right)\right|^2
 +\left|D_{-i\lambda}\left(z\right)\right|^2\right.\\
&\left.+
\lambda \left|D_{-i\lambda-1}\left(z\right)\right|^2
+\lambda\left|D_{i\lambda-1}\left(-iz\right)\right|^2\right\}. \nonumber
\end{align}
The last expression can be further simplified using the identity
\begin{equation}
\label{D-identity-1}
\left|D_{i\lambda}\left(v e^{i\pi/4}\right)\right|^2 -\lambda \left|D_{i\lambda-1}\left(v e^{i\pi/4}\right)\right|^2=e^{-\pi\lambda/2}
\end{equation}
valid for all real $v$ and $\lambda$. 
It  follows from Eq.~(\ref{useful-identity}) upon replacing $\lambda$ with $-\lambda$ and setting $z = v e^{i\pi/4}$.
Thus we arrive at the following alternative
representation for Eq.~(\ref{J}):
\begin{equation}
\label{J-1}
\begin{split}
& J (\lambda, c ) = \int\limits_{-\infty}^\infty \frac{dk  l_e}{2\pi}e^{-3\pi\lambda/2}
\Bigl[ e^{-{\pi\lambda}/{2}} + \\
& \left. \lambda \left| D_{i\lambda-1}\left(-\sqrt{2} e^{i\pi/4} c \right)\right|^2+
\lambda \left| D_{i\lambda-1}\left(\sqrt{2} e^{i\pi/4} c \right)\right|^2\right].
\end{split}
\end{equation}
Note that this expression is symmetric under the transformation $c \to -c$, it  is more convenient for numerical calculations 
and for finding the asymptotic behavior as $c \to \pm\infty$.

\bibliography{library-short}

\end{document}